\documentclass[aps,superscriptaddress,eqsecnum,nofootinbib,showpacs,preprintnumbers]{revtex4-2}
\usepackage[utf8]{inputenc}
\usepackage{float}
\usepackage{hyperref}
\usepackage{amsmath}
\usepackage{amsfonts}
\usepackage{latexsym}
\usepackage{xcolor}
\usepackage{graphicx}
\usepackage{xcolor}
\usepackage{framed}
\usepackage{amssymb}
\usepackage{graphicx, rotating}
\usepackage{epsfig}
\usepackage{latexsym}
\usepackage{bm}
\usepackage{slashed}
\usepackage{hyperref}
\usepackage{epstopdf}
\usepackage{slashed}
\usepackage{tabularx}
\usepackage{cancel}
\usepackage{booktabs}

\begin{document}

\title{Spontaneous scalarization of interacting quark stars: the role of the trace of the stress--energy tensor}

\author{Stella Kiorpelidi}
\email{stellak.postdoc@ucentral.cl}
\affiliation{Vicerrector\'ia Acad\'emica, Universidad Central de Chile, Toesca 1783, Santiago 8320000, Chile}

\author{Robert B. Mann}
\email{rbmann@uwaterloo.ca}
\affiliation{Dept. of Physics and Astronomy, University of Waterloo, Waterloo, Ontario, Canada N2L 3G1}

\date{\today}

\begin{abstract}
Spontaneous scalarization of compact stars is driven by the trace $T$ of the matter stress--energy tensor: for a coupling function $\alpha(\phi)\simeq\beta\phi$, the general-relativistic (GR) configuration becomes tachyonically unstable where $\beta T>0$. We study this mechanism for self-bound quark stars described by the equation of state of interacting quark matter, whose interaction strength $\bar\lambda$ interpolates between the MIT bag model and a stiff limit. In the bag model the trace is negative throughout the star. Interactions raise it and, for $\bar\lambda\gtrsim1.017$, create on the radially stable branch an inner region with $T>0$, in stars with compactness above $C^\star\simeq0.291$. We construct the scalarized solutions for the Damour--Esposito-Far\`ese (DEF) and Mendes--Ortiz (MO) couplings. For $\beta<0$, where the critical coupling reaches at most $\beta\simeq-4.35$ almost independently of $\bar\lambda$, both couplings give branches that connect two points of the GR sequence,  with larger deviations from GR for DEF than for MO. For $\beta>0$ the DEF branches extend toward lower central pressures, where the GR star is linearly stable, and can develop an off-center pressure maximum, whereas the bounded MO coupling prevents this feedback and its branches extend toward higher pressures.  At high central pressure the GR sequences, the critical couplings,  and the MO branches are governed by the scale-free core of the star, which determines how they approach their limits.
\end{abstract}

\maketitle

\section{Introduction}
\label{sec:Introduction}

Scalar--tensor theories are among the oldest and best-motivated extensions of general relativity (GR)~\cite{Brans:1961sx,Damour:1992we}. In their simplest form, gravity is mediated by the metric together with a single scalar field $\phi$ that couples to matter via a conformal factor $A(\phi)$. The strength of this coupling is $\alpha(\phi)\equiv d\ln A/d\phi$, which, following Damour and Esposito-Far\`ese (DEF)~\cite{Damour:1993hw,Damour:1996ke}, is expanded about the asymptotic value $\phi_0$ of the field, $\alpha(\phi)=\alpha_0+\beta_0(\phi-\phi_0)+\dots$, with $\alpha_0\equiv\alpha(\phi_0)$ and $\beta_0\equiv\alpha'(\phi_0)$. Solar System experiments constrain $\alpha_0^2\lesssim10^{-5}$ but leave $\beta_0$ essentially free~\cite{Damour:1996ke,Bertotti:2003rm}, making scalar--tensor theories indistinguishable from GR in the weak-field regime. DEF showed that this does not guarantee GR-like behavior in the strong-field regime. For $\alpha_0\simeq0$ and sufficiently negative $\beta_0$, a compact star can undergo spontaneous scalarization: the GR configuration becomes tachyonically unstable, and the star may settle into a new equilibrium with a nontrivial scalar profile, even though $\alpha_0$ is tiny~\cite{Damour:1993hw,Damour:1996ke}. The phenomenon has since become a paradigm for nonperturbative strong-field deviations from GR; see Ref.~\cite{Doneva:2022ewd} for a review.

The origin of spontaneous scalarization lies in the coupling of the scalar field to the trace $T$ of the matter stress--energy tensor. Linearizing the scalar equation about the GR configuration gives a perturbation with effective mass squared $\mu^2_{\rm eff}=-4\pi\beta_0T$, so the GR star becomes tachyonically unstable only where $\beta_0T>0$. For ordinary matter $T<0$, and a negative $\beta_0$ is required. For neutron stars, scalarization then sets in below a critical value $\beta_0\simeq-4.35$, whose precise value depends on the nuclear equation of state (EOS)~\cite{Harada:1997mr,Silva:2014ora}.  For a massless scalar, binary-pulsar timing now excludes the spontaneous scalarization of neutron stars over the observed mass range, for all the EOSs considered~\cite{Zhao:2022vig}.  A positive $\beta_0$, by contrast, requires $T>0$, i.e.\ a pressure exceeding one third of the energy density somewhere in the star. In neutron stars this occurs only in the most compact configurations of sufficiently stiff EOSs~\cite{Mendes:2014ufa,Palenzuela:2015ima,Podkowka:2018gib}. This regime is only weakly constrained by observations: pulsar-timing tests can be evaded even when neutron stars scalarize~\cite{Mendes:2019zpw}, and only values $\beta_0\gtrsim\mathcal{O}(10^3)$ for the DEF coupling are disfavored~\cite{Palenzuela:2015ima}. Unlike the case $\beta_0<0$, the end state of this instability is sensitive to the details of the coupling function, ranging from gravitational collapse to spontaneous scalarization~\cite{Mendes:2016fby}. In particular, the DEF coupling, whose $\alpha(\phi)$ is unbounded, and the coupling of Mendes and Ortiz (MO), whose $\alpha(\phi)$ is bounded, coincide at quadratic order but lead to markedly different scalarized branches~\cite{Mendes:2016fby,Ji:2025ati}.

 If quark matter, rather than ordinary nuclear matter, is the true ground state of hadronic matter, compact objects could be self-bound stars of deconfined quarks~\cite{Alcock:1986hz,Haensel:1986qb}. In the original proposal this state is strange quark matter, composed of up, down and strange quarks~\cite{Witten:1984rs,Farhi:1984qu}.  Unlike neutron-star matter, which is not self-bound and whose density falls continuously to zero at the surface, self-bound quark matter reaches zero pressure at a finite density, so quark stars end at a finite surface density. In the MIT bag model~\cite{Chodos:1974je} the quarks form a conformal (traceless) gas, and the entire trace is carried by the bag constant, $T=-4B_{\rm eff}$. The trace is therefore uniform throughout the star and nonzero at its surface. This is the opposite of the neutron-star profile. 

 More recently it has been pointed out that the ground state could instead be quark matter composed only of up and down quarks~\cite{Holdom:2017gdc}. Zhang and Mann proposed a unified description of interacting quark matter (IQM) that covers both possibilities, and also includes perturbative QCD corrections and color superconductivity through a single dimensionless interaction strength $\bar\lambda$~\cite{Zhang:2020jmb}.  They showed that the compact objects observed so far, including the $\sim2.6\,M_\odot$ secondary of GW190814~\cite{LIGOScientific:2020zkf}, are compatible with interacting quark stars. Increasing $\bar\lambda$ stiffens the EOS and raises the trace, so the IQM family interpolates continuously between stars with $T<0$ everywhere and stars with an inner region where $T>0$.

Scalarized quark stars were first considered in Ref.~\cite{Fauzi:2019cra} for scalar- and vector-Coulomb EOSs, using a logarithmic coupling function. More recently  strange quark stars with perturbative-QCD and color-superconducting corrections in the DEF model were studied~\cite{Nazdik:2026uzw}. They restricted to $\beta_0<0$ on the grounds that $T<0$ throughout the star. The possibility of a positive-trace core, and hence of $\beta_0>0$ scalarization, has not been explored.

In this paper we ask how the trace of the quark-matter stress--energy tensor determines whether the GR configuration of a quark star becomes unstable against scalarization, where along the equilibrium sequence this happens, for which sign and magnitude of $\beta_0$, and which scalarized equilibria exist. We consider both the DEF and the MO coupling functions, in order to separate the features fixed by the matter from those fixed by the coupling.

Our paper is organized as follows. In Sec.~\ref{sec:setup} we set up the scalar--tensor framework and the equations for static stars, construct the GR quark-star sequences for interacting quark matter, analyze the trace of the stress--energy tensor along them, and determine the regions of tachyonic instability for both signs of the coupling. In Sec.~\ref{sec:scalarized} we construct the scalarized solutions for the DEF and MO couplings, first for $\beta<0$ and then for $\beta>0$, where the two couplings lead to qualitatively different branches, and we analyze how the scalar field modifies the pressure profile, in particular whether the pressure maximum moves off center. We summarize our results in Sec.~\ref{sec:conclusions}. In Appendix~\ref{app:asymptotic} we derive the high-pressure limit from the scale-free form of the field equations, first for the GR sequences and the critical couplings and then for the scalarized branches of the MO coupling. We use geometric units $G=c=1$ and signature $(-,+,+,+)$.

\section{Quark stars in scalar--tensor theory}
\label{sec:setup}

\subsection{Scalar--tensor theory}
\label{sec:ST}

We consider a single massless scalar field $\Psi$ nonminimally coupled to gravity. In the Jordan frame the action reads
\begin{equation}
S=\frac{1}{16\pi}\int d^4x\sqrt{-g}\left[\Psi R-\frac{\omega(\Psi)}{\Psi}\,g^{\mu\nu}\nabla_\mu\Psi\nabla_\nu\Psi\right]+S_{\rm m}[\Psi_{\rm m};g_{\mu\nu}],
\label{eq:Jordan}
\end{equation}
where $\Psi_{\rm m}$ denotes the matter fields. They couple only to $g_{\mu\nu}$, which is therefore the physical metric: test bodies follow its geodesics, and the matter stress--energy tensor is conserved, $\nabla_\mu T^{\mu\nu}=0$. Brans--Dicke theory corresponds to constant $\omega$~\cite{Brans:1961sx}. The nonminimal coupling is removed by the conformal transformation $\tilde g_{\mu\nu}=\Psi\,g_{\mu\nu}$, together with the field redefinition $(d\ln\Psi/d\phi)^2=4/(2\omega+3)$. This brings the action to the Einstein frame~\cite{Damour:1992we},
\begin{equation}
S=\frac{1}{16\pi}\int d^4x\sqrt{-\tilde g}\left[\tilde R-2\,\tilde g^{\mu\nu}\nabla_\mu\phi\nabla_\nu\phi\right]+S_{\rm m}\big[\Psi_{\rm m};A^2(\phi)\,\tilde g_{\mu\nu}\big],
\label{eq:Einstein}
\end{equation}
in which gravity is minimally coupled and the scalar couples to matter through the conformal factor $A(\phi)=\Psi^{-1/2}$, with physical metric $g_{\mu\nu}=A^2(\phi)\tilde g_{\mu\nu}$. The strength of the scalar--matter coupling is
\begin{equation}
\alpha(\phi)\equiv\frac{d\ln A}{d\phi},\qquad \alpha^2=\frac{1}{2\omega(\Psi)+3} .
\label{eq:alpha}
\end{equation}
A constant $\omega$ gives a constant $\alpha$, for which spontaneous scalarization cannot occur; a field-dependent coupling is required. Since the two frames are related by a field redefinition, observables computed consistently in either frame agree.

Varying Eq.~\eqref{eq:Einstein} gives the field equations
\begin{align}
\tilde G_{\mu\nu}&=8\pi\tilde T_{\mu\nu}+2\nabla_\mu\phi\nabla_\nu\phi-\tilde g_{\mu\nu}\tilde g^{\alpha\beta}\nabla_\alpha\phi\nabla_\beta\phi ,
\label{eq:EinsteinEq}\\
\tilde\Box\phi&=-4\pi\,\alpha(\phi)\,\tilde T ,
\label{eq:scalarEq}
\end{align}
where $\tilde T_{\mu\nu}=A^2T_{\mu\nu}$ is the Einstein-frame stress--energy tensor and $\tilde T=A^4T$ its trace. The scalar is therefore sourced by the trace of the physical stress--energy tensor. For a perfect fluid with energy density $\rho$ and pressure $p$, measured in the physical frame,
\begin{equation}
T=3p-\rho .
\label{eq:trace}
\end{equation}
In the Einstein frame matter is no longer separately conserved, $\tilde\nabla_\mu\tilde T^\mu{}_\nu=\alpha(\phi)\tilde T\,\nabla_\nu\phi$, which expresses the exchange of energy and momentum between matter and scalar.

The scalar--matter coupling is controlled by the logarithmic derivative $\alpha(\phi)$ of the coupling function. As in Sec.~\ref{sec:Introduction}, we expand $\ln A$ about the asymptotic value $\phi_0$ of the scalar,
\begin{equation}
\ln A(\phi)=\alpha_0(\phi-\phi_0)+\frac12\beta_0(\phi-\phi_0)^2+\dots .
\end{equation}
Weak-field experiments probe $\alpha_0$, the linear stability of the GR solution is controlled by $\beta_0$, and higher orders matter only in the nonlinear regime. We restrict our considerations to coupling functions with a stationary point at $\phi_0$,
\begin{equation}
A(\phi_0)=1,\qquad A'(\phi_0)=0,\qquad A''(\phi_0)=\beta_0 ,
\label{eq:Aconditions}
\end{equation}
so that $\alpha_0=0$ and all post-Newtonian deviations vanish. We shall consider two such couplings, both with $\phi_0=0$: the DEF coupling~\cite{Damour:1993hw,Damour:1996ke},
\begin{equation}
A_{\rm DEF}(\phi)=e^{\beta_0\phi^2/2},\qquad \alpha_{\rm DEF}(\phi)=\beta_0\phi ,
\label{eq:DEF}
\end{equation}
and the MO coupling~\cite{Mendes:2016fby},
\begin{equation}
A_{\rm MO}(\phi)=\left[\cosh\left(\sqrt3\,\beta_0\phi\right)\right]^{1/(3\beta_0)},\qquad
\alpha_{\rm MO}(\phi)=\frac{1}{\sqrt3}\tanh\left(\sqrt3\,\beta_0\phi\right).
\label{eq:MO}
\end{equation}
Both satisfy Eq.~\eqref{eq:Aconditions} and agree up to quadratic order in $\phi$, $\ln A=\beta_0\phi^2/2+\mathcal O(\phi^4)$; they differ only in the nonlinear regime. Since $\beta_0$ is their only parameter, we write $\beta\equiv\beta_0$ from now on for simplicity.

\subsection{Static, spherically symmetric stars}
\label{sec:static}

For a static, spherically symmetric configuration we write the Einstein-frame metric as
\begin{equation}
d\tilde s^2=-e^{2\Phi(r)}dt^2+\left(1-\frac{2m(r)}{r}\right)^{-1}dr^2+r^2d\Omega^2 ,
\label{eq:metric}
\end{equation}
where $m(r)$ is the mass function and $\Phi(r)$ the lapse potential. With $\psi\equiv d\phi/dr$, the equations of hydrostatic equilibrium read~\cite{Damour:1993hw,Silva:2014ora}
\begin{subequations}
\label{eq:STTOV}
\begin{align}
\frac{dm}{dr}&=4\pi A^4r^2\rho+\frac12r(r-2m)\psi^2 ,\label{eq:STm}\\
\frac{d\Phi}{dr}&=\frac{4\pi A^4r^2p}{r-2m}+\frac12r\psi^2+\frac{m}{r(r-2m)} ,\label{eq:STPhi}\\
\frac{d\psi}{dr}&=\frac{4\pi A^4r}{r-2m}\Big[\alpha(\rho-3p)+r(\rho-p)\psi\Big]-\frac{2(r-m)}{r(r-2m)}\psi ,\label{eq:STpsi}\\
\frac{dp}{dr}&=-(\rho+p)\left(\frac{d\Phi}{dr}+\alpha\psi\right) .\label{eq:STp}
\end{align}
\end{subequations}
The lapse $\Phi$ appears only through $\Phi'$, which is given algebraically by Eq.~\eqref{eq:STPhi}, thus Eqs.~\eqref{eq:STm}, \eqref{eq:STpsi} and \eqref{eq:STp} form a closed system for $\{m,\phi,\psi,p\}$ once an EOS is given.

\emph{Boundary conditions.} Regularity at the center requires
\begin{equation}
m(0)=0,\qquad p(0)=p_c,\qquad \phi(0)=\phi_c,\qquad \psi(0)=0 .
\label{eq:BCcenter}
\end{equation}
The stellar surface $r=r_s$ is defined by $p(r_s)=0$. At large $r$ the solution must be asymptotically flat,
\begin{equation}
\tilde g_{tt}\simeq-1+\frac{2M}{r},\qquad \tilde g_{rr}\simeq1+\frac{2M}{r},\qquad
\phi\simeq\phi_\infty+\frac{D_s}{r},
\label{eq:asymp}
\end{equation}
up to terms of order $r^{-2}$, which defines the ADM mass $M$ and the scalar charge $D_s$. We require the scalar to approach its cosmological value, $\phi_\infty=\phi_0=0$. For a given central pressure $p_c$, this condition fixes the central value $\phi_c$, which is therefore not a free parameter but an eigenvalue of the problem. The scalar charge is likewise determined by $p_c$ and is not an independent integration constant. Since $\alpha(\phi_0)=0$ and $A(\phi_0)=1$, the ADM masses of the Einstein and Jordan frames coincide.

\emph{Interior--exterior matching.} In the exterior, Eqs.~\eqref{eq:STTOV} with $\rho=p=0$ describe a static, spherically symmetric, asymptotically flat solution of Einstein gravity minimally coupled to a massless scalar, i.e.\ the Fisher--Janis--Newman--Winicour solution~\cite{Fisher:1948yn,Janis:1968zz}. Integrating the exterior equations analytically, $M$, $D_s$ and $\phi_\infty$ are expressed in terms of the values of the fields at the surface $r_s$~\cite{Damour:1993hw,Damour:1996ke,Silva:2014ora}:
\begin{subequations}
\label{eq:matching}
\begin{align}
M&=r_s^2\Phi_s'\left(1-\frac{2m(r_s)}{r_s}\right)^{1/2}
\exp\left[-\frac{\Phi_s'}{\sqrt{\Phi_s'^2+\psi_s^2}}\,\mathcal{F}_s\right],\label{eq:ADM}\\
D_s&=-\frac{\psi_s}{\Phi_s'}\,M,\label{eq:Ds}\\
\phi_\infty&=\phi_s+\frac{\psi_s}{\sqrt{\Phi_s'^2+\psi_s^2}}\,\mathcal{F}_s,\label{eq:phiinf}
\end{align}
\end{subequations}
where
\begin{equation}
\begin{gathered}
\mathcal{F}_s\equiv{\rm arctanh}\,\frac{\sqrt{\Phi_s'^2+\psi_s^2}}{\Phi_s'+1/r_s},\qquad
\Phi_s'=\frac12r_s\psi_s^2+\frac{m(r_s)}{r_s(r_s-2m_s)} ,
\end{gathered}
\end{equation}
the latter following from Eq.~\eqref{eq:STPhi} at $p=0$. Because the exterior scalar field carries energy, the ADM mass differs from the value of the mass function at the surface, $M\neq m(r_s)$. For $\psi_s=0$ the exterior is Schwarzschild, and Eqs.~\eqref{eq:matching} reduce to $M=m(r_s)$, $D_s=0$ and $\phi_\infty=\phi_s$.

\subsection{The trivial solution: quark stars in general relativity}
\label{sec:trivial}

Under Eq.~\eqref{eq:Aconditions}, the constant configuration $\phi\equiv0$ solves the scalar equation~\eqref{eq:scalarEq}, since its source $\alpha(0)\tilde T$ vanishes. The scalar-gradient terms in Eq.~\eqref{eq:EinsteinEq} vanish as well, and since $A(0)=1$ the Einstein and Jordan frames coincide. Equations~\eqref{eq:STTOV} then reduce to the Tolman--Oppenheimer--Volkoff (TOV) equations,
\begin{equation}
\frac{dm}{dr}=4\pi r^2\rho,\qquad
\frac{dp}{dr}=-(\rho+p)\frac{m+4\pi r^3p}{r(r-2m)} .
\label{eq:TOV}
\end{equation}
Every quark star of GR is therefore also a solution of the scalar--tensor theory, for either coupling~\eqref{eq:DEF} or~\eqref{eq:MO}. We refer to it as the trivial, or GR, branch. Equations~\eqref{eq:TOV} are integrated outward from the center with $m(0)=0$ and $p(0)=p_c$ until $p(R)=0$, which defines the radius $R$ and the mass $M=m(R)$.

We describe the stellar matter with the unified EOS for interacting quark matter of Zhang and Mann~\cite{Zhang:2020jmb}, which includes perturbative QCD (pQCD) corrections and color superconductivity. It follows from the grand potential
\begin{equation}
\Omega(\mu)=-\frac{\xi_4a_4}{4\pi^2}\mu^4-\frac{\xi_{2a}\Delta^2-\xi_{2b}m_s^2}{\pi^2}\mu^2+B_{\rm eff},
\label{eq:Omega}
\end{equation}
where $\mu$ is the average quark chemical potential. The quartic term describes the quark gas, with $a_4\le1$ parametrizing pQCD corrections. The quadratic term combines the color-superconducting gap $\Delta$ and the strange-quark mass $m_s$, with phase-dependent coefficients $(\xi_4,\xi_{2a},\xi_{2b})$. The effective bag constant $B_{\rm eff}$ accounts for the nonperturbative QCD vacuum energy and may be flavor dependent~\cite{Holdom:2017gdc}. With $p=-\Omega$ and $\rho=\Omega+\mu\,\partial p/\partial\mu$, the EOS depends on $B_{\rm eff}$ and on a single interaction strength,
\begin{equation}
\lambda=\frac{\xi_{2a}\Delta^2-\xi_{2b}m_s^2}{\sqrt{\xi_4a_4}} .
\label{eq:lambda}
\end{equation}
Since $B_{\rm eff}$ is then the only dimensionful scale, we introduce the dimensionless variables~\cite{Zdunik:2000xx,Haensel:2007yy,Zhang:2020jmb}
\begin{equation}
\begin{gathered}
\bar\rho=\frac{\rho}{4B_{\rm eff}},\quad
\bar p=\frac{p}{4B_{\rm eff}},\quad
\bar r=r\sqrt{4B_{\rm eff}},\\
\bar m=m\sqrt{4B_{\rm eff}},\quad
\bar\lambda=\frac{\lambda^2}{4B_{\rm eff}} .
\end{gathered}
\label{eq:units}
\end{equation}
The structure equations~\eqref{eq:TOV} take the same form in these variables, while $B_{\rm eff}$ drops out of the EOS, which becomes
\begin{equation}
\bar p=\frac13(\bar\rho-1)+\frac{4\bar\lambda}{9\pi^2}\left[-1+{\rm sgn}(\lambda)\sqrt{1+\frac{3\pi^2}{\bar\lambda}\left(\bar\rho-\frac14\right)}\,\right] .
\label{eq:IQM}
\end{equation}
The interaction strength $\bar\lambda$ is therefore the only free parameter, and all results hold for any value of $B_{\rm eff}$. As in Ref.~\cite{Zhang:2020jmb}, we take $\lambda>0$; quark matter with $\lambda<0$ is included in the recent analysis of Ref.~\cite{Nazdik:2026uzw}. Since $\partial\bar p/\partial\bar\lambda>0$, a larger $\bar\lambda$ gives a stiffer EOS.

For $\bar\lambda\to0$ the second term of Eq.~\eqref{eq:IQM} vanishes, and the EOS reduces to the MIT bag model~\cite{Chodos:1974je,Farhi:1984qu},
\begin{equation}
\bar p=\frac13(\bar\rho-1)\qquad\Longleftrightarrow\qquad p=\frac13\left(\rho-4B_{\rm eff}\right),
\label{eq:bag}
\end{equation}
where the second form is in physical units. In this limit the quarks form a conformal gas, $p_q=\rho_q/3$, which is traceless. The bag constant enters the matter Lagrangian as a constant vacuum energy, $\mathcal L_{\rm m}\supset-B_{\rm eff}$, which contributes $-B_{\rm eff}\,g_{\mu\nu}$ to $T_{\mu\nu}$. Hence $\rho=\rho_q+B_{\rm eff}$ and $p=p_q-B_{\rm eff}$, and the whole trace of the stress--energy tensor is carried by the bag constant, $T=-4B_{\rm eff}$.

In the opposite limit, $\bar\lambda\to\infty$, Eq.~\eqref{eq:IQM} tends to $\bar p=\bar\rho-1/2$. As $\bar\lambda$ increases from $0$ to $\infty$, the squared sound speed increases from $c_s^2=1/3$ to $c_s^2=1$, and the surface density, $\rho_s=\rho(p=0)$, decreases from $4B_{\rm eff}$ to $2B_{\rm eff}$. In all cases $\rho_s$ is finite: quark matter is self-bound, and the star ends at a finite density.

\begin{figure}[H]
\centering
\includegraphics[width=0.45\linewidth]{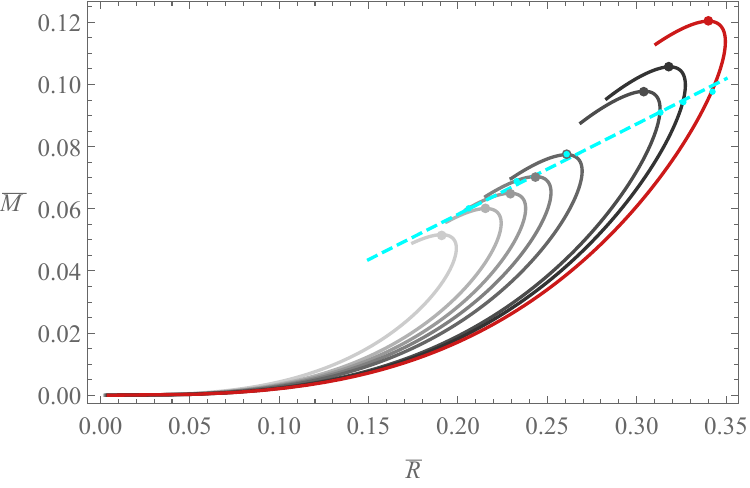}
\caption{GR mass--radius curves of interacting quark stars, with $\bar M=M\sqrt{4B_{\rm eff}}$ and $\bar R=R\sqrt{4B_{\rm eff}}$, for $\bar\lambda=0$ (MIT bag model), $0.1$, $0.25$, $0.5$, $1$, $5$, $10$ (light gray to black). The red curve is the limit $\bar\lambda\to\infty$, $\bar p=\bar\rho-1/2$. Filled dots mark the maximum-mass configurations, which separate the stable from the unstable branch. Cyan dots mark the stars with vanishing trace at the center, $\bar p_c=\bar p_\star$ (Eq.~\eqref{eq:pstar}), which separate stars with $T<0$ throughout from stars with a central region where $T>0$. The cyan dashed line, $\bar M=C^\star\bar R$ with $C^\star\simeq0.291$, is a one-parameter fit of constant compactness to these points.}
\label{fig:MR_IQM}
\end{figure}

Figure~\ref{fig:MR_IQM} shows the GR mass--radius curves for several values of $\bar\lambda$; they reproduce those of Ref.~\cite{Zhang:2020jmb}. In the bag limit, the maximum-mass (TOV) configuration has $\bar R_{\rm TOV}=0.1909$, $\bar M_{\rm TOV}=0.05168$ and $\bar p_{c,\rm TOV}=1.271$. For $B_{\rm eff}=60\,{\rm MeV/fm^3}$, within the strange-matter stability window $57.5\lesssim B_{\rm eff}\,[{\rm MeV/fm^3}]\lesssim92$~\cite{Farhi:1984qu}, this corresponds to $R_{\rm TOV}\simeq10.7$~km and $M_{\rm TOV}\simeq1.96\,M_\odot$. As $\bar\lambda$ increases, the maximum-mass configuration moves to $(\bar M_{\rm TOV},\bar R_{\rm TOV})\simeq(0.120,0.340)$ for $\bar\lambda\to\infty$.

By the static turning-point criterion~\cite{HTWW1965}, radial stability changes only where $dM/dp_c=0$. Because quark stars are self-bound, there is no minimum-mass turning point. The stable branch therefore extends from $\bar p_c\to0$, where the density is nearly uniform and $M\propto R^3$, up to the TOV point. Beyond it the configurations are radially unstable. As $\bar p_c\to\infty$ the sequence winds into a spiral around a limiting point, and the mass approaches its limit through damped oscillations in $\ln\bar p_c$ (Appendix~\ref{app:asymptotic}).

\subsection{The trace of the trivial solution}
\label{sec:trace}

In dimensionless form the trace of the stress--energy tensor reads $\bar T=T/(4B_{\rm eff})=3\bar p-\bar\rho$. In the bag limit, $\bar\lambda=0$, the trace is $\bar T=-1$ throughout every star, independently of its compactness.

\begin{figure}[H]
\centering
\includegraphics[width=0.44\textwidth]{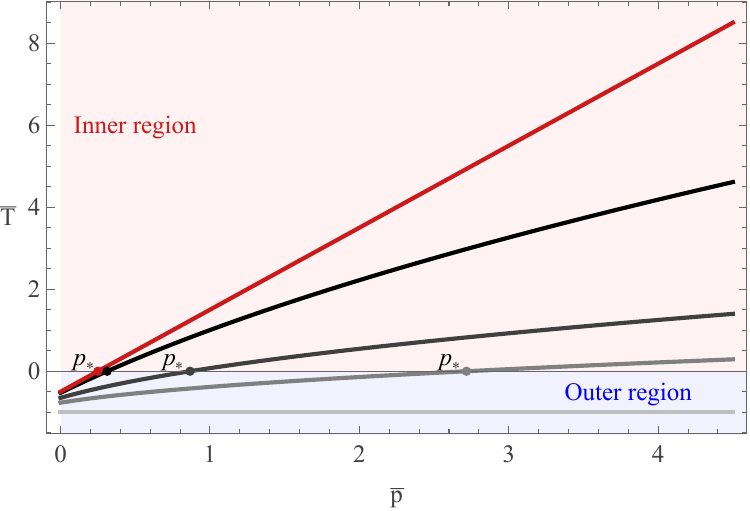}
\hfill
\includegraphics[width=0.46\textwidth]{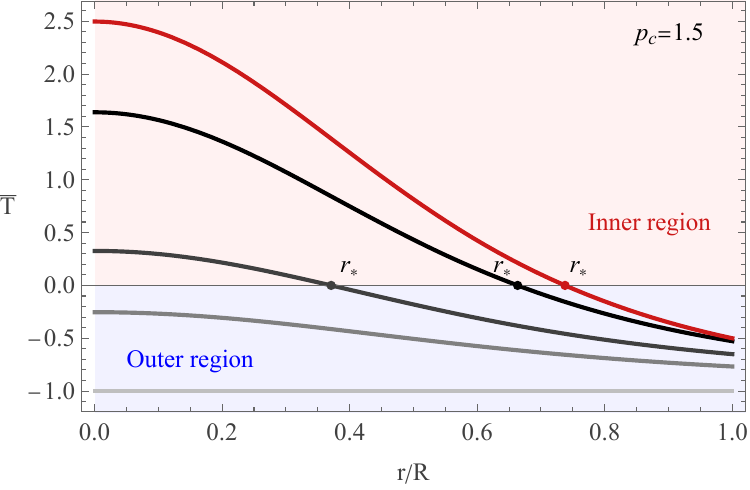}
\caption{Trace $\bar T=3\bar p-\bar\rho$ for $\bar\lambda=0$, $0.25$, $1$, $10$ (light to dark gray) and $\bar\lambda\to\infty$ (red). Left: $\bar T$ as a function of $\bar p$, fixed by the EOS; dots mark $\bar p_\star$. Right: radial profiles $\bar T(r/R)$ of GR stars with $\bar p_c=1.5$; dots mark $r_\star$. Red (blue) shading indicates $T>0$ ($T<0$), i.e.\ the inner (outer) region. Note that $\bar T(R)=-\bar\rho_s\neq0$.}
\label{fig:trace}
\end{figure}

For interacting quark matter the trace depends on the pressure (Fig.~\ref{fig:trace}, left). Since $\partial\bar p/\partial\bar\lambda>0$ at fixed $\bar\rho$, a given pressure is reached at a lower energy density in a stiffer EOS. Hence $\partial\bar T/\partial\bar\lambda>0$ at fixed $\bar p$: increasing $\bar\lambda$ raises the trace everywhere in the star. At the surface $\bar p=0$ while the density remains finite, since quark matter is self-bound, so that $\bar T_s=-\bar\rho_s\neq0$; its magnitude decreases from $1$ at $\bar\lambda=0$ to $1/2$ as $\bar\lambda\to\infty$. In the interior, the trace changes sign, $\bar p=\bar\rho/3$, at
\begin{equation}
\bar p_\star=\frac14+\frac{\pi^2}{16\bar\lambda} .
\label{eq:pstar}
\end{equation}

The trace profile of a given star therefore depends both on $\bar\lambda$ and on its central pressure. Stars with $\bar p_c>\bar p_\star$ contain an \emph{inner region}, $r<r_\star$, where $T>0$, surrounded by an \emph{outer region}, $r_\star<r\le R$, where $T<0$. Here $\bar p(r_\star)=\bar p_\star$, and $r_\star$ is unique because the pressure decreases monotonically outward. At fixed $\bar p_c$ an inner region exists only for $\bar\lambda>\pi^2/[16(\bar p_c-1/4)]$, and it grows with $\bar\lambda$. For $\bar p_c=1.5$, for example, the threshold is $\bar\lambda\simeq0.49$, and $r_\star/R\simeq0.37$, $0.66$ and $0.74$ for $\bar\lambda=1$, $10$ and $\infty$, respectively (Fig.~\ref{fig:trace}, right).

The condition $\bar p_c>\bar p_\star$ can also be expressed in terms of the compactness $C=\bar M/\bar R$. Along each GR sequence we identify the star with vanishing central trace, $\bar p_c=\bar p_\star$ (cyan points in Fig.~\ref{fig:MR_IQM}). For $0.25\le\bar\lambda\le\infty$ its compactness lies in the range $C\in[0.286,0.297]$, and a one-parameter fit of the form $\bar M=C^\star\bar R$ to these configurations gives $C^\star\simeq0.291$. On the stable branch, where $C$ increases monotonically with $\bar p_c$, stars with $C\gtrsim C^\star$ contain an inner region with $T>0$.

For neutron stars, Podkowka \emph{et al.}~\cite{Podkowka:2018gib} found, over $2\times10^4$ causal piecewise-polytropic EOSs sharing the same low-density crust, that the star with $T_c=0$ has $C=0.262^{+0.011}_{-0.017}$ (90\% confidence interval), although its mass and radius vary widely; Ji and Shao~\cite{Ji:2025ati} confirmed that realistic nuclear EOSs develop a core with $T>0$ only above this compactness. Our value $C^\star\simeq0.291$ is $11\%$ larger and lies above this interval: self-bound quark stars, which end at a finite surface density, reach $T_c=0$ at a larger compactness than gravitationally bound neutron stars.

\begin{figure}[H]
\centering
\includegraphics[width=0.45\linewidth]{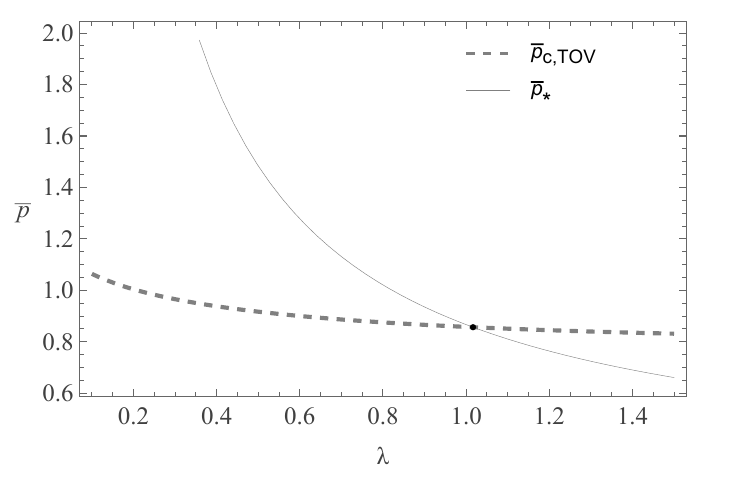}
\caption{Central pressure of the maximum-mass star, $\bar p_{c,\rm TOV}$ (dashed), and the pressure $\bar p_\star$ at which the trace changes sign (solid), as functions of $\bar\lambda$. The curves intersect at $\bar\lambda_c\simeq1.017$, $\bar p_c\simeq0.857$ (dot). For $\bar\lambda<\bar\lambda_c$ every star on the stable branch has $T<0$ throughout; for $\bar\lambda>\bar\lambda_c$ stable stars with $\bar p_\star<\bar p_c<\bar p_{c,\rm TOV}$ contain an inner region with $T>0$.}
\label{fig:lambdac}
\end{figure}

Whether stars on the stable branch can contain an inner region depends on where $\bar p_\star$ lies relative to $\bar p_{c,\rm TOV}$ (Fig.~\ref{fig:lambdac}). The two curves cross at
\begin{equation}
\bar\lambda_c\simeq1.017,\qquad \bar p_\star(\bar\lambda_c)=\bar p_{c,\rm TOV}(\bar\lambda_c)\simeq0.857 .
\label{eq:lambdac}
\end{equation}
For $\bar\lambda<\bar\lambda_c$ the trace is negative throughout every star on the stable branch. For $\bar\lambda>\bar\lambda_c$ the stable stars with $\bar p_\star<\bar p_c<\bar p_{c,\rm TOV}$ contain an inner region, and this window widens as $\bar\lambda$ grows. Equivalently, $\bar\lambda_c$ is approximately the value at which the compactness of the maximum-mass star reaches $C^\star$: in the bag limit $C_{\rm TOV}\simeq0.27<C^\star$, while for $\bar\lambda\to\infty$, $C_{\rm TOV}\simeq0.35>C^\star$.

\subsection{Tachyonic instability of the trivial solution}
\label{sec:tachyonic}

Perturbing the scalar about the trivial solution, $\phi=\delta\phi$, and using $\alpha(\phi)\simeq\beta\,\delta\phi$, Eq.~\eqref{eq:scalarEq} linearizes to
\begin{equation}
\Box\,\delta\phi=\mu_{\rm eff}^2\,\delta\phi,\qquad
\mu_{\rm eff}^2=-4\pi\beta T ,
\label{eq:master}
\end{equation}
where the tildes have been dropped because $A(0)=1$ on the background. The GR star is tachyonically unstable where $\mu^2_{\rm eff}<0$, i.e.\ where $\beta T>0$. For $\beta<0$ this requires $T<0$, which holds throughout bag-model stars and in the outer region of every interacting quark star. For $\beta>0$ it requires $T>0$, which holds only in the inner region of interacting quark stars with $\bar p_c>\bar p_\star$. Since Eq.~\eqref{eq:master} involves only $A''(0)=\beta$, the onset of the instability is the same for the DEF and MO couplings.

A negative $\mu^2_{\rm eff}$ somewhere in the star is not sufficient: the tachyonic region must be deep and wide enough to support a growing mode. The threshold is set by the marginal, zero-frequency mode, which defines a critical coupling $\beta_{\rm crit}(\bar p_c)$. We restrict to the monopole sector, since higher multipoles acquire a centrifugal barrier $\ell(\ell+1)/r^2$ and are always more stable~\cite{Harada:1997mr,Doneva:2022ewd}. For a static perturbation on the GR background, writing $u(r)\equiv r\,\delta\phi(r)$ and eliminating the metric derivatives with the TOV equations~\eqref{eq:TOV}, Eq.~\eqref{eq:master} becomes
\begin{equation}
r^2(r-2m)\,u''+r\big[2m-4\pi r^3(\rho-p)\big]u'-\big[2m-4\pi r^3(\rho-p)+4\pi\beta r^3(\rho-3p)\big]u=0 ,
\label{eq:marginal}
\end{equation}
valid for any EOS, in which $\beta$ enters only through the term proportional to the trace. Regularity at the center requires $u\simeq r$. Outside the star the static monopole solution that vanishes at infinity is $\delta\phi\propto\ln(1-2M/r)$, so the interior solution must satisfy, at $r=R$,
\begin{equation}
\delta\phi(R)=\frac{R(R-2M)}{2M}\ln\left(1-\frac{2M}{R}\right)\delta\phi'(R) .
\label{eq:marginal_bc}
\end{equation}
For each $\bar p_c$ we integrate Eq.~\eqref{eq:marginal} from the center and determine $\beta_{\rm crit}$ as the value of $\beta$ of smallest magnitude for which Eq.~\eqref{eq:marginal_bc} holds, corresponding to the nodeless zero-frequency mode~\cite{Harada:1997mr}. The GR star is tachyonically unstable for $\beta<\beta_{\rm crit}(\bar p_c)$ when $\beta<0$, and for $\beta>\beta_{\rm crit}(\bar p_c)$ when $\beta>0$. We denote the two thresholds by $\beta^{-}_{\rm crit}$ and $\beta^{+}_{\rm crit}$, respectively.

\begin{figure}[H]
\centering
\includegraphics[width=\textwidth]{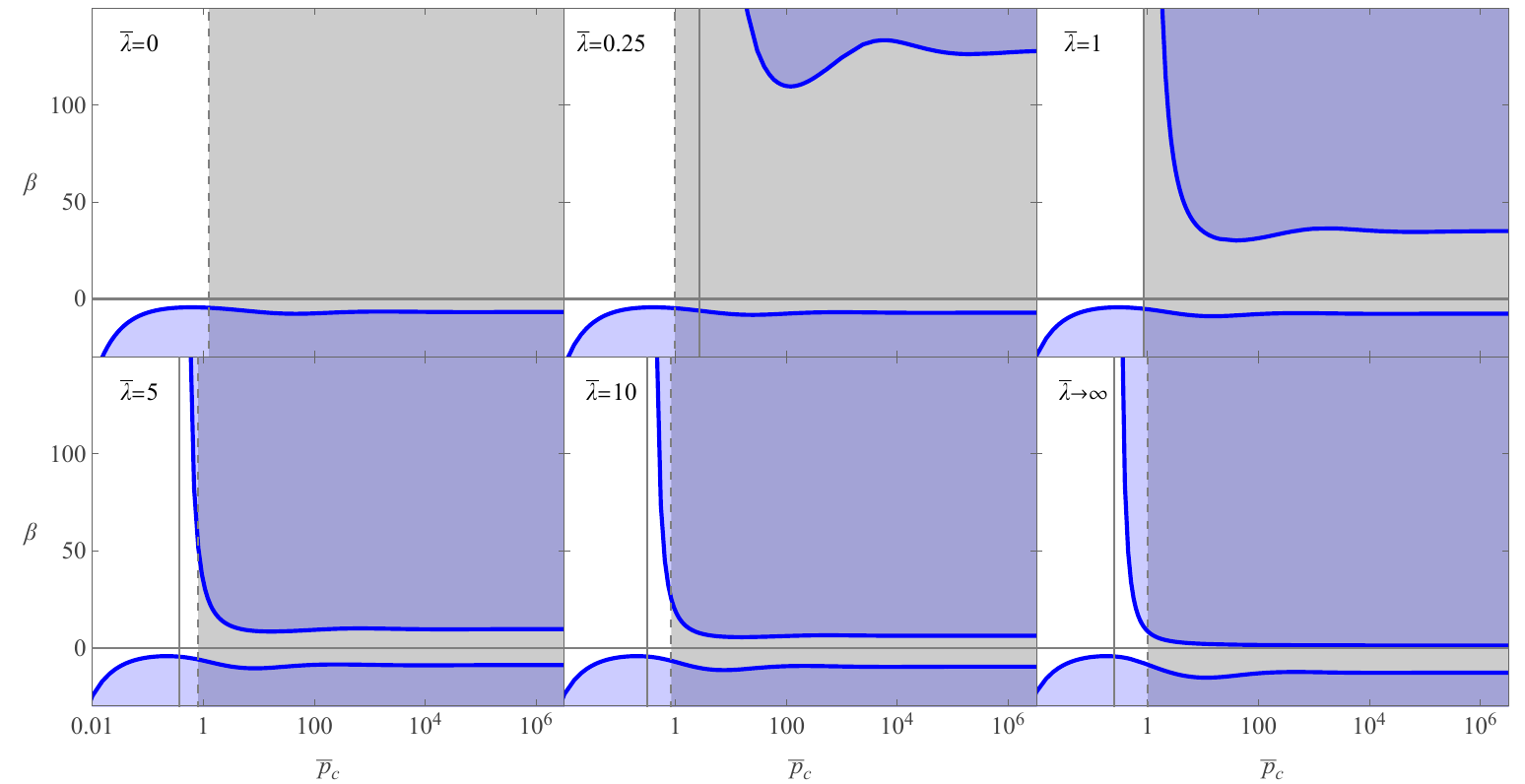}
\caption{Regions of tachyonic instability of the GR sequence in the $(\bar p_c,\beta)$ plane for $\bar\lambda=0$, $0.25$, $1$, $5$, $10$ and $\bar\lambda\to\infty$. Blue curves: critical coupling $\beta_{\rm crit}(\bar p_c)$ for both signs of the coupling. Blue shading: tachyonically unstable configurations, $\beta<\beta^-_{\rm crit}$ for $\beta<0$ and $\beta>\beta^+_{\rm crit}$ for $\beta>0$. Gray shading: radially unstable branch, $\bar p_c>\bar p_{c,\rm TOV}$, bounded by the dashed vertical line. Solid vertical line: $\bar p_c=\bar p_\star$, below which $T<0$ throughout the star; the $\beta>0$ curve diverges there. For $\bar\lambda=0$ only the $\beta<0$ instability exists.}
\label{fig:regions}
\end{figure}

Figure~\ref{fig:regions} shows the resulting regions of instability in the $(\bar p_c,\beta)$ plane for several values of $\bar\lambda$, from $\bar\lambda=0$ for the MIT model to $\bar\lambda\to\infty$ for the stiff limit. The blue curves are $\beta_{\rm crit}(\bar p_c)$ for both signs of the coupling, and the blue shading marks the configurations whose GR solution is tachyonically unstable. The gray shading marks the radially unstable branch, $\bar p_c>\bar p_{c,\rm TOV}$, whose boundary is the dashed vertical line. The solid vertical line marks $\bar p_c=\bar p_\star$: to its left the trace is negative throughout the star, and to its right the star contains an inner region with $T>0$.

For $\beta<0$ and for every $\bar\lambda$, $\beta^-_{\rm crit}$ increases with the central pressure along the quark-star sequence until it reaches a maximum, $\beta_{\rm crit}^{\max}$, and then decreases. As $\bar p_c\to\infty$ it approaches a finite limit $\beta^-_{{\rm crit},\infty}$ through damped oscillations in $\ln\bar p_c$ (Appendix~\ref{app:asymptotic}). This is intriguing, since $\beta_{\rm crit}$ is a value of the coupling constant rather than a property of the star, yet it approaches its limit in the same way as the mass. The reason is that $\beta_{\rm crit}$ is an eigenvalue of the static perturbation equation~\eqref{eq:marginal}, and therefore inherits the damped oscillations of the GR background on which this equation is solved. 

The interaction strength affects the peak and the high-pressure part of this curve differently. Near the peak, $\bar p_c<\bar p_\star$ for every $\bar\lambda>0$, so the trace is negative throughout the star, and $\beta_{\rm crit}^{\max}$ barely moves, from $\simeq-4.348$ at $\bar\lambda=0$ to $\simeq-4.338$ for $\bar\lambda\to\infty$, close to the value $\beta\simeq-4.35$ usually quoted for neutron stars~\cite{Harada:1997mr,Harada:1998ge}. A larger $\bar\lambda$ raises the trace and thus reduces $|T|$, which weakens the tachyonic region, but at fixed $\bar p_c$ it also increases the compactness of the star, which strengthens the instability; we interpret the nearly constant peak as the result of these two opposite effects. At high pressure, stars with $\bar\lambda>0$ contain an inner region with $T>0$, which opposes the instability for $\beta<0$ and grows with $\bar\lambda$. A more negative coupling is then needed, so that the minimum of $\beta^-_{\rm crit}$ deepens and $\beta^-_{{\rm crit},\infty}$ becomes more negative as $\bar\lambda$ increases (Table~\ref{tab:asymptotic}). For fixed $\beta<0$ the window of central pressures that scalarizes therefore shrinks as $\bar\lambda$ increases. In all cases, since $\beta_{\rm crit}^{\max}$ is reached on the radially stable branch for every $\bar\lambda$, the window of each $\beta<\beta_{\rm crit}^{\max}$ contains radially stable stars.

For $\beta>0$ the roles of the two regions are reversed: the inner region drives the instability and the outer region opposes it. For $\bar\lambda=0$ there is no inner region, and no instability exists for any $\beta>0$. For $\bar\lambda>0$, $\beta^+_{\rm crit}$ diverges as $\bar p_c\to\bar p_\star$, where the inner region shrinks to the center and an arbitrarily large coupling is needed to destabilize the star. As $\bar p_c$ increases the inner region grows and $\beta^+_{\rm crit}$ falls steeply. For finite $\bar\lambda$ it reaches a minimum $\beta_{\rm crit}^{\min}$ and then approaches $\beta^+_{{\rm crit},\infty}$ through damped oscillations inherited from the GR background, as for $\beta<0$.  For $\bar\lambda\to\infty$, instead, $\delta\phi$ itself oscillates in the high-pressure core, and 
as we show in Appendix~\ref{app:asymptotic} (see 
Eq.~\eqref{eq:betaplus} and Table~\ref{tab:asymptotic}),  
$\beta^+_{\rm crit}$ has no minimum but decreases monotonically to $1$.

Increasing $\bar\lambda$ lowers $\bar p_\star$ (Eq.~\eqref{eq:pstar}), enlarges the inner region and weakens the opposing outer region, so the thresholds decrease strongly. Whether the instability affects radially stable stars depends on the position of $\bar p_\star$ relative to $\bar p_{c,\rm TOV}$ (Eq.~\eqref{eq:lambdac}). For $\bar\lambda=0.25$ and $1$, below $\bar\lambda_c$, the unstable region is confined to the radially unstable branch, whereas for $\bar\lambda=5$, $10$ and $\bar\lambda\to\infty$ it overlaps the stable branch.

For $\bar\lambda\to\infty$ the smallest coupling that destabilizes a radially stable star is $\beta\simeq8.42$, reached at the maximum-mass configuration. For neutron stars described by a polytrope with adiabatic index $3$ the corresponding value is $\beta_0\simeq15$~\cite{Mendes:2016fby}. This lowest value is set by the maximum compactness of a GR-stable star and is therefore strongly EOS dependent~\cite{Mendes:2016fby}; the smaller value found here reflects the larger maximum compactness of the stiff quark-star sequence.
The two signs of the coupling thus respond in opposite ways to the same change in the trace. Since $\partial\bar T/\partial\bar\lambda>0$, increasing $\bar\lambda$ weakens the outer region with $T<0$, which drives the instability for $\beta<0$, and strengthens the inner region with $T>0$, which drives it for $\beta>0$. Accordingly, $\beta<0$ probes the outer region, present in every quark star, while $\beta>0$ requires a sufficiently large inner region, which on the stable branch only strongly interacting quark matter provides.

\section{Scalarized quark stars}
\label{sec:scalarized}

Our aim is to determine the existence and structure of the scalarized equilibria. Their radial stability and an energy balance analysis relative to the GR configurations with the same baryonic mass, which determine whether they are realized, are beyond the scope of this paper and will be addressed in a separate study. 

We construct scalarized solutions by integrating the full system~\eqref{eq:STTOV} with the boundary conditions~\eqref{eq:BCcenter}. For each central pressure, the central value $\phi_c$ is adjusted until the asymptotic value obtained from Eq.~\eqref{eq:phiinf} vanishes, $\phi_\infty=0$, and the ADM mass and the scalar charge then follow from Eqs.~\eqref{eq:ADM} and~\eqref{eq:Ds}. We consider only the fundamental, nodeless solutions, in which $\phi$ has no zero inside the star; for sufficiently large $|\beta|$, solutions with nodes also exist~\cite{Mendes:2016fby,Ji:2025ati}. Since the field equations are invariant under $\phi\to-\phi$ for both couplings, every scalarized solution has a partner with opposite sign of $\phi$, $\phi_c$ and $D_s$, and the same mass and radius; we show only the solutions with $\phi_c>0$. 

The radial coordinate in Eqs.~\eqref{eq:STTOV} is the areal radius of the Einstein-frame metric, so the surface $r_s$, at which $p=0$, is an Einstein-frame radius. We present instead the physical areal radius of the star, measured with the Jordan-frame metric, $R=A(\phi_s)\,r_s$, where $\phi_s\equiv\phi(r_s)$. On the GR branch, and at the points where the scalarized branches bifurcate from it, $A(\phi_s)=1$ and the two radii coincide. The ADM mass is the same in both frames, since $A(\phi_0)=1$ and $\alpha(\phi_0)=0$, whereas $\phi_c$ and $D_s$ refer to the Einstein-frame scalar field. We characterize the scalarized solutions by $\phi_c$ and by the charge-to-mass ratio $-\eta\equiv\bar D_s/\bar M$, where $\bar D_s=D_s\sqrt{4B_{\rm eff}}$, and we compare stars at equal compactness $C=\bar M/\bar R$.

\subsection{Negative coupling}
\label{sec:scal_neg}

\begin{figure}[H]
\centering
\includegraphics[width=\linewidth]{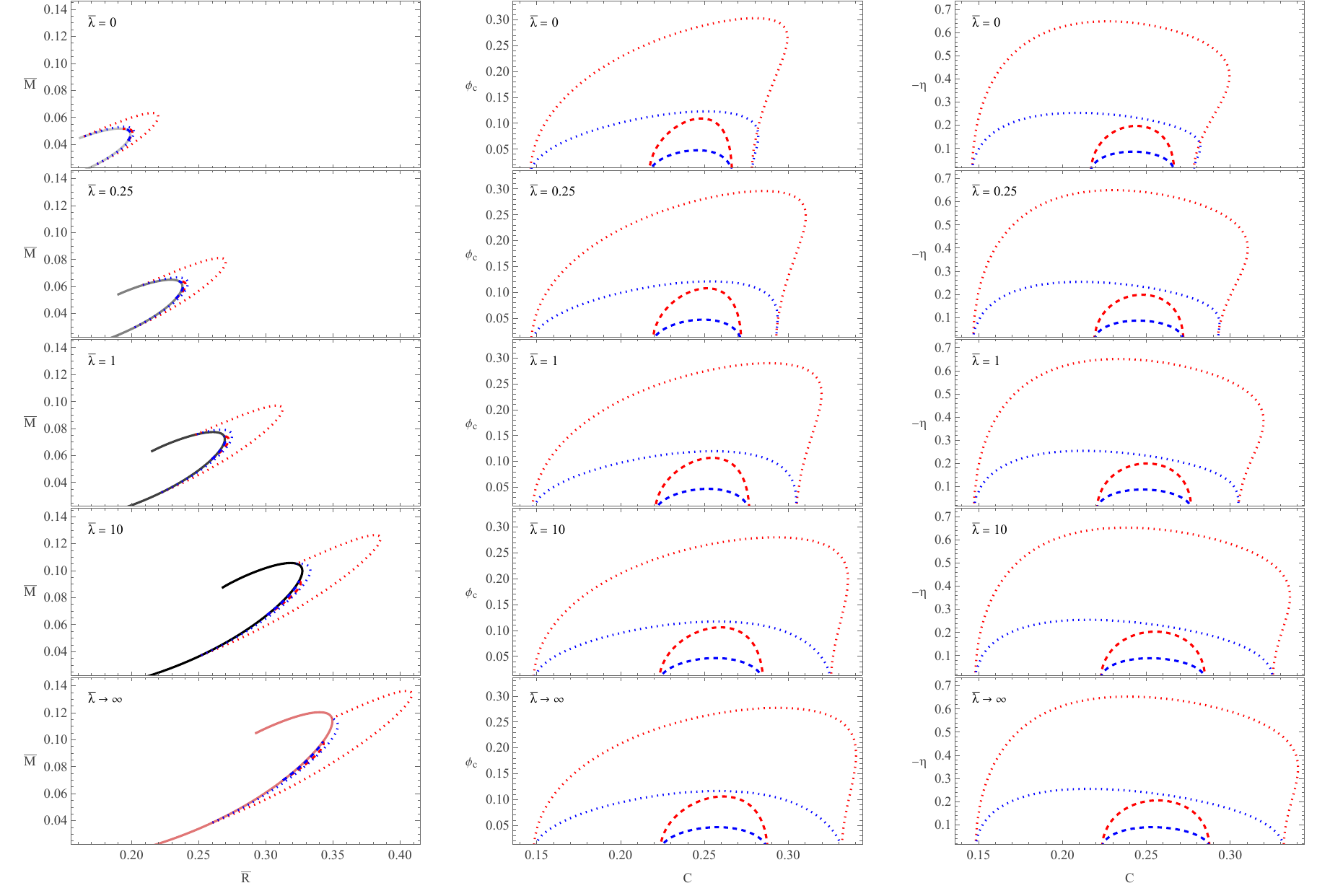}
\caption{Scalarized quark stars for $\beta<0$, for the DEF (red) and MO (blue) couplings. Rows: $\bar\lambda=0$, $0.25$, $1$, $10$ and $\bar\lambda\to\infty$. Left: mass--radius relation, omitting the small-mass part of the curve. Middle: central scalar field $\phi_c$ as a function of the compactness $C=\bar M/\bar R$. Right: effective scalar coupling $-\eta=\bar D_s/\bar M$ as a function of $C$. Solid lines: GR branch. Dashed lines: $\beta=-4.5$. Dotted lines: $\beta=-6$. Each scalarized branch connects two points of the GR branch, which are the same for both couplings.  For both values of $\beta$ the MO branches deviate less from GR than the DEF branches, with smaller $\phi_c$ and $-\eta$.}
\label{fig:scal_neg}
\end{figure}

Figure~\ref{fig:scal_neg} shows the scalarized branches for $\beta=-4.5$ and $\beta=-6$, for the DEF and MO couplings and for $\bar\lambda$ from the bag limit to $\bar\lambda\to\infty$. In every case the scalarized branch connects two points of the GR sequence, at which $\phi_c$ and $-\eta$ vanish. These are the points where $\beta^{-}_{\rm crit}(\bar p_c)=\beta$ (Fig.~\ref{fig:regions}), and between them the GR star is tachyonically unstable. Since the bifurcation points depend only on $\beta=A''(0)$, they are the same for the two couplings, as Fig.~\ref{fig:scal_neg} confirms.

For $\beta=-4.5$, just below the maximum $\beta_{\rm crit}^{\max}\simeq-4.35$ of the threshold, the two bifurcation points are close to each other, and the scalarized branch is short: it covers a narrow interval of compactness, and the scalar field remains weak. For $\beta=-6$ the bifurcation points move apart along the sequence, the lower one onto the stable branch at much smaller compactness, and the scalarized branch extends over a wide range of central pressures.

The two couplings lead to different branches for both values of $\beta$, and the difference grows with the scalar field, since the couplings coincide only for small $\phi$.  Both couplings give stars with larger radii than GR stars of the same mass on the stable branch, but the deviations are much smaller for MO. For $\beta=-4.5$ both branches remain close to GR in the mass--radius plane. For $\beta=-6$ the DEF branches exceed $\bar M_{\rm TOV}$ for every $\bar\lambda$, whereas the MO branches exceed it only slightly, and only for small $\bar\lambda$. Since $|\alpha_{\rm MO}(\phi)| < |\alpha_{\rm DEF}(\phi)|$ for every $\phi \neq 0$, the MO branches have smaller $\phi_c$ and $-\eta$ at the same compactness. The maximum $\phi_c$ is about $0.1$ for DEF and $0.05$ for MO at $\beta=-4.5$, and about $0.3$ and $0.12$, respectively, at $\beta=-6$.

The dependence on $\bar\lambda$ follows from the behavior of the threshold in Sec.~\ref{sec:tachyonic}. The lower bifurcation point lies at low central pressure, where the trace is negative throughout the star for every $\bar\lambda$. As near the maximum of $\beta^-_{\rm crit}$, a larger $\bar\lambda$ there reduces $|T|$ but increases the compactness, and the two effects nearly compensate, so that, as a function of the compactness, the lower bifurcation point is almost independent of $\bar\lambda$. At higher central pressure, by contrast, the stars become more compact as $\bar\lambda$ increases, while their inner region with $T>0$ grows and opposes the instability, so that $\beta^-_{\rm crit}$ becomes more negative and a given $\beta$ crosses it at higher central pressure, in stars of larger compactness. The upper bifurcation point therefore moves to larger compactness as $\bar\lambda$ increases, and the deviations from GR extend over a wider range of compactness.

\subsection{Positive coupling}
\label{sec:scal_pos}

For $\beta>0$ the instability is driven by the inner region with $T>0$, which on the stable branch exists only for $\bar\lambda>\bar\lambda_c$ (Sec.~\ref{sec:trace}). We therefore consider $\bar\lambda=5$, $10$ and $\bar\lambda\to\infty$.  Since the inner region occupies only part of a stable star and the outer region opposes the instability, large couplings are needed to destabilize stars on the stable branch (Fig.~\ref{fig:regions}). We choose $\beta=50$, $60$, $100$ and $200$ as representative values. For all of them the scalarized branch bifurcates from the radially stable part of the GR sequence, except for $\beta=50$ at $\bar\lambda=5$, where the bifurcation point lies just beyond the maximum-mass configuration. In contrast to the case $\beta<0$, the scalarized branches of the DEF and MO couplings differ qualitatively already in their global structure, and we discuss them separately.

\subsubsection{DEF coupling}
\label{sec:scal_pos_DEF}

\begin{figure}[H]
\centering
\includegraphics[width=\linewidth]{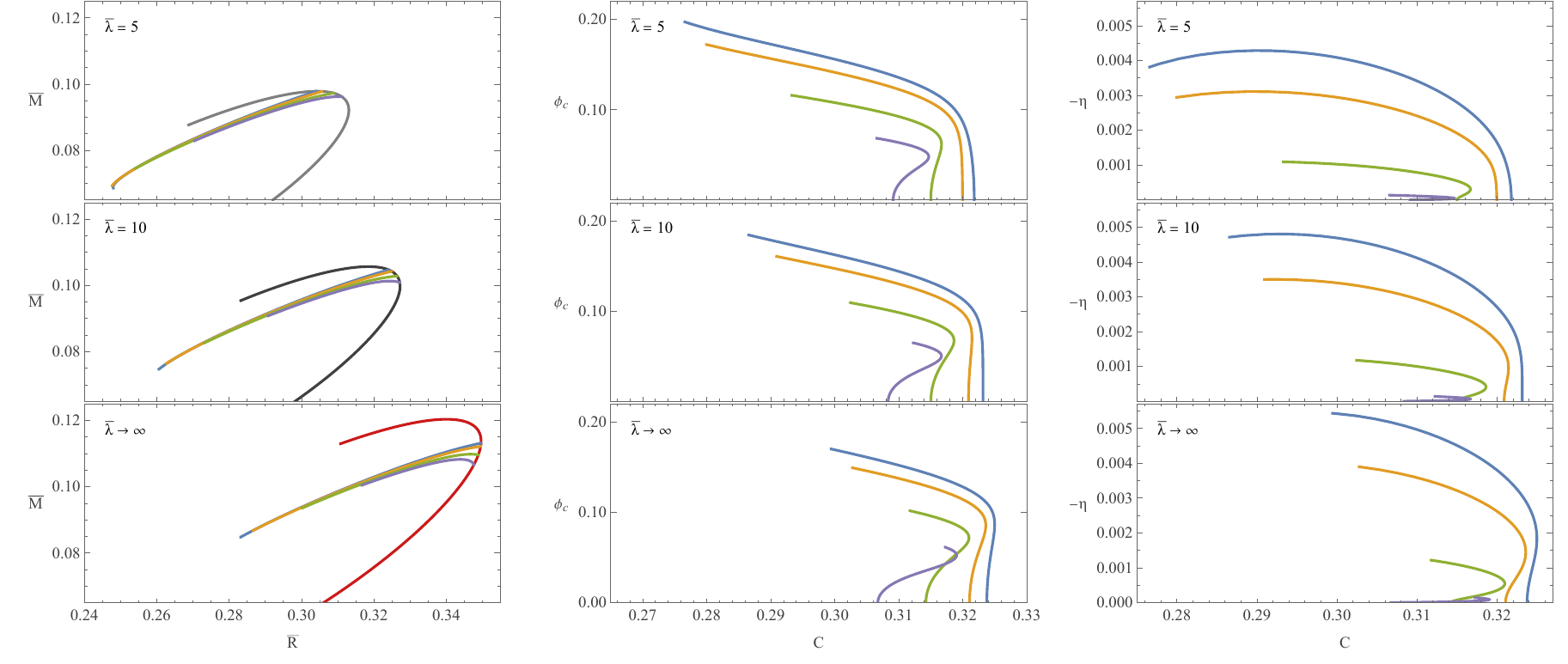}
\caption{Scalarized quark stars for $\beta>0$ with the DEF coupling, for $\beta=50$ (blue), $60$ (orange), $100$ (green) and $200$ (purple). Rows: $\bar\lambda=5$, $10$ and $\bar\lambda\to\infty$. Left: mass--radius relation, omitting the small-mass part of the curve; the GR branch is shown in gray ($\bar\lambda=5$), black ($\bar\lambda=10$) and red ($\bar\lambda\to\infty$). Middle: central scalar field $\phi_c$ as a function of the compactness $C=\bar M/\bar R$. Right: effective scalar coupling $-\eta=\bar D_s/\bar M$ as a function of $C$. The scalarized branches bifurcate from the GR sequence and extend toward lower central pressures and smaller radii, without returning to it.}
\label{fig:pos_C_DEF}
\end{figure}

Figure~\ref{fig:pos_C_DEF} shows the scalarized branches of the DEF coupling. Each branch bifurcates from the GR sequence at the central pressure where $\beta^{+}_{\rm crit}(\bar p_c)=\beta$ and extends toward lower central pressures. Unlike the case $\beta<0$, the branch therefore does not extend into the tachyonically unstable region of the GR sequence but into the region where the GR star is linearly stable, and the scalarized and GR solutions coexist there. The central scalar field grows from zero at the bifurcation point as the central pressure decreases. Along the branch the stars become smaller, while the mass is not always monotonic: for some $\beta$ and $\bar\lambda$ it first increases, reaches a maximum and then decreases. There is no second bifurcation point: as $\bar p_c$ decreases, the branches do not return to the GR sequence but terminate at a central pressure above $\bar p_\star$. This is expected, since for $\beta>0$ a nontrivial scalar field requires a region with $T>0$, i.e.\ a pressure above $\bar p_\star$. A similar structure was found for neutron stars with the DEF coupling and $\beta>0$, whose branches also develop toward the central density at which the trace vanishes at the center~\cite{Mendes:2016fby,Ji:2025ati}.

\subsubsection{MO coupling}
\label{sec:scal_pos_MO}

\begin{figure}[H]
\centering
\includegraphics[width=\linewidth]{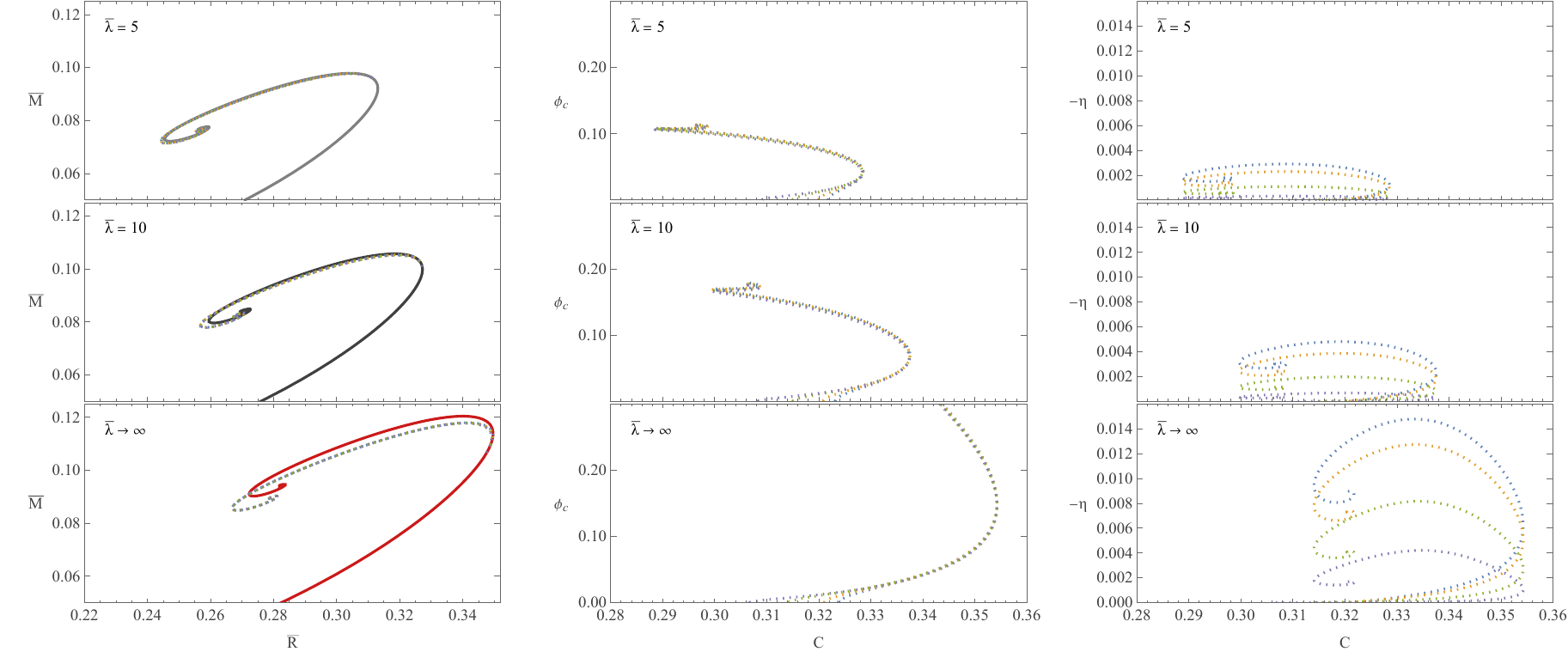}
\caption{Scalarized quark stars for $\beta>0$ with the MO coupling. Colors as in Fig.~\ref{fig:pos_C_DEF}: $\beta=50$ (blue), $60$ (orange), $100$ (green) and $200$ (purple); the scalarized branches are dotted. Rows: $\bar\lambda=5$, $10$ and $\bar\lambda\to\infty$. Left: mass--radius relation, omitting the small-mass part of the curve, with the GR branch in gray ($\bar\lambda=5$), black ($\bar\lambda=10$) and red ($\bar\lambda\to\infty$). Middle: central scalar field $\phi_c$ as a function of the compactness $C=\bar M/\bar R$. Right: effective scalar coupling $-\eta=\bar D_s/\bar M$ as a function of $C$. The scalarized branches bifurcate from the GR sequence at a single point and extend toward higher central pressures, where the GR star is tachyonically unstable.}
\label{fig:pos_MO}
\end{figure}

Figure~\ref{fig:pos_MO} shows the scalarized branches of the MO coupling for the same values of $\beta$ and $\bar\lambda$ as in Fig.~\ref{fig:pos_C_DEF}. As for the DEF coupling, each branch bifurcates from the GR sequence at the central pressure where $\beta^{+}_{\rm crit}(\bar p_c)=\beta$, and there is a single bifurcation point. The branches, however, develop in the opposite direction: they extend toward higher central pressures, into the region where the GR star is tachyonically unstable, as for neutron stars with this coupling~\cite{Mendes:2016fby, Ji:2025ati}.

No branch returns to the GR sequence: the mass, $\phi_c$ and $-\eta$ start from their GR values at the bifurcation point, and no second bifurcation point exists. The maximum mass of the scalarized stars lies below $\bar M_{\rm TOV}$, and in the mass--radius plane the branches end in spirals, as the GR sequence does, approaching a limiting configuration through damped oscillations (Appendix~\ref{app:asymptotic}). As functions of the compactness, $\phi_c$ and $-\eta$ grow from zero, and the branches for different $\beta$ nearly coincide and reach almost the same maximum compactness, beyond which the two quantities approach their high-pressure limit in different ways (Appendix~\ref{app:asymptoticST}). The charge-to-mass ratio, like the mass, is built from global quantities and follows the same damped-oscillation law, so that the $-\eta(C)$ curves also end in spirals. The central field, by contrast, is a local quantity defined at the center of the star: for finite $\bar\lambda$ it approaches a finite limit through damped oscillations with an additional term, Eq.~\eqref{eq:phicfinite}, whereas for $\bar\lambda\to\infty$ it grows logarithmically with the central pressure, Eq.~\eqref{eq:phicslope}.

 The near coincidence of the branches reflects the saturation of the MO coupling. Once $\sqrt3\,\beta|\phi|\gtrsim1$, $\alpha_{\rm MO}\simeq\pm1/\sqrt3$ and $\ln A_{\rm MO}\simeq|\phi|/\sqrt3-\ln2/(3\beta)$, so that the coupling depends on $\beta$ only through a constant that is small for large $\beta$. For the values $\beta\geq50$ considered here this occurs already at $|\phi|\sim10^{-2}$, well below the central values reached along the branches, so that the structure of the core is nearly independent of $\beta$. The branches therefore reach almost the same maximum compactness and approach the high-pressure limit with the same exponents, while their limiting values differ slightly, by an amount that decreases as $\beta$ increases. In the outer region with $T<0$ the field is suppressed and falls back into the linear regime, $\alpha_{\rm MO}\simeq\beta\phi$, so that the scalar charge, which is set by the field leaving the star, retains its dependence on $\beta$: the magnitude of $-\eta$ decreases as $\beta$ increases. 

\subsection{Pressure profiles}
\label{sec:pressure}

In GR the pressure of a static star always decreases outward: the hydrostatic equation reads $p'=-(\rho+p)\Phi'$, and the gravitational pull $\Phi'$ is positive everywhere, so the central pressure is also the maximum pressure. In scalar--tensor theories this is no longer guaranteed. The scalar field exerts an additional force on the matter, which can oppose gravity and, if strong enough, reverse the pressure gradient near the center. The maximum pressure, and with it the densest matter, then lies in a shell rather than at the center, and $\bar p_c$ no longer measures the highest pressure in the star. 

In the hydrostatic equation~\eqref{eq:STp} the gravitational pull $\Phi'$ is supplemented by the scalar force $\alpha\psi=d\ln A/dr$. Near the center, with $m\simeq\frac{4\pi}{3}A_c^4\rho_c r^3$, $A_c\equiv A(\phi_c)$ and $\alpha_c\equiv\alpha(\phi_c)$, Eq.~\eqref{eq:STpsi} gives $\psi\simeq\frac{4\pi}{3}A_c^4\alpha_c(\rho_c-3p_c)\,r$, and Eq.~\eqref{eq:STp} becomes
\begin{equation}
p'\simeq-\frac{4\pi}{3}A_c^4(\rho_c+p_c)(\rho_c+3p_c)(1-\Gamma)\,r,\qquad
\Gamma\equiv\frac{\alpha_c^2\,(3p_c-\rho_c)}{\rho_c+3p_c},
\label{eq:Gamma}
\end{equation}
where $\Gamma$ is the ratio of the scalar force to the gravitational pull at the center in the Einstein frame. Its sign is that of $T_c$, independently of the coupling and of the sign of $\beta$, and three regimes follow. For $\Gamma<0$, i.e.\ $T_c<0$, the scalar force adds to gravity, and the pressure decreases faster than in GR. For $0<\Gamma<1$ the scalar force opposes gravity but is weaker than the gravitational pull, so the pressure still decreases, but more slowly. For $\Gamma>1$ the scalar force overcomes the gravitational pull at the center, the pressure increases outward, and its maximum lies off center. This last regime requires $T_c>0$, i.e.\ $\bar p_c>\bar p_\star$, together with a sufficiently large $|\alpha_c|$.

\begin{figure}[H]
\centering
\includegraphics[width=0.45\linewidth]{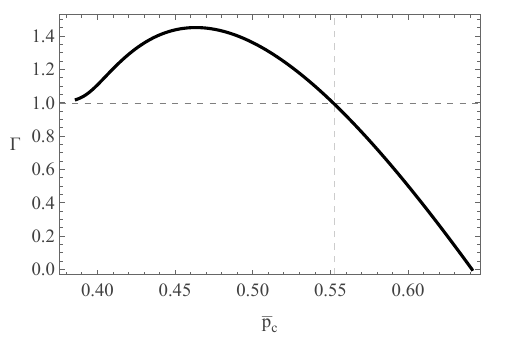}\hfill
\includegraphics[width=0.45\linewidth]{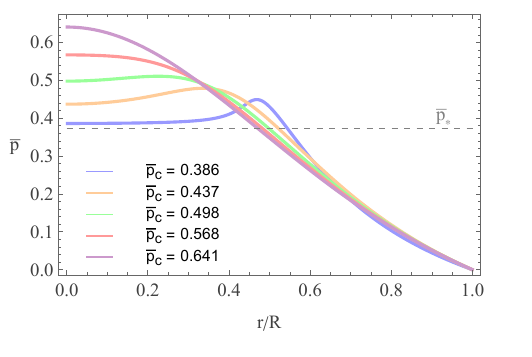}
\caption{Scalarized quark stars with the DEF coupling for $\beta=100$ and $\bar\lambda=5$. Left: central ratio $\Gamma$, Eq.~\eqref{eq:Gamma}, along the branch; $\Gamma>1$ for $\bar p_c<0.552$. Right: pressure profiles $\bar p(r/R)$ for central pressures from $\bar p_c=0.641$, at the bifurcation, to the end of the branch at $\bar p_c=0.386$. The dashed line marks $\bar p_\star\simeq0.373$, above which $T>0$. For $\Gamma<1$ the pressure decreases monotonically, as in GR; for $\Gamma>1$ its maximum lies off center.}
\label{fig:gamma_DEFpositive}
\end{figure}

\begin{figure}[H]
\centering
\includegraphics[width=0.45\linewidth]{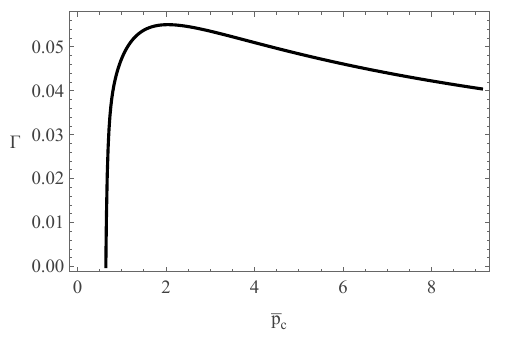}\hfill
\includegraphics[width=0.45\linewidth]{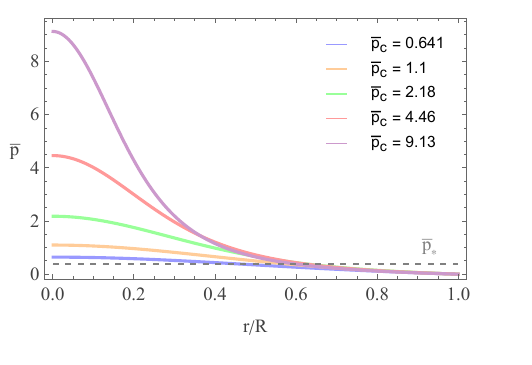}
\caption{Same as Fig.~\ref{fig:gamma_DEFpositive} for the MO coupling. Left: $\Gamma$ along the branch, which extends from the bifurcation at $\bar p_c=0.641$ toward higher central pressures. Right: pressure profiles for selected central pressures. Since $\Gamma<1/3$, the pressure decreases monotonically in all cases.}
\label{fig:gamma_MOpositive}
\end{figure}

\begin{figure}[H]
\centering
\includegraphics[width=0.45\linewidth]{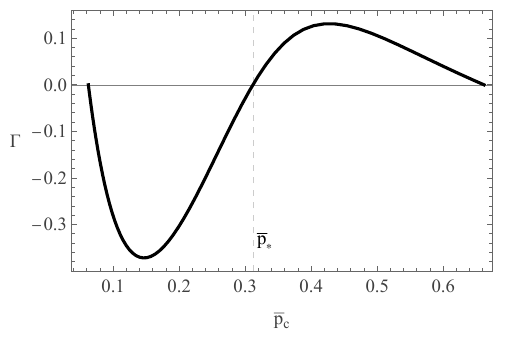}\hfill
\includegraphics[width=0.45\linewidth]{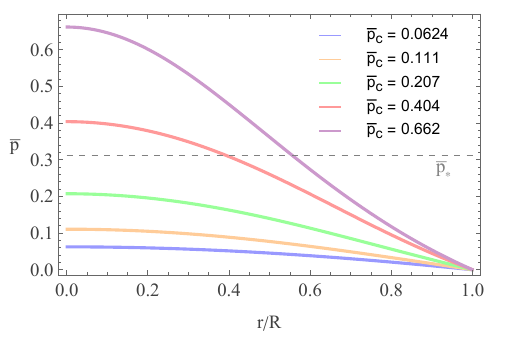}
\caption{Same as Fig.~\ref{fig:gamma_DEFpositive} for $\beta=-6$ and $\bar\lambda=10$. Left: $\Gamma$ along the branch; the dashed line marks $\bar p_\star$, where $T_c$ changes sign. Right: pressure profiles for selected central pressures, from the lower bifurcation point at $\bar p_c=0.0624$ to the upper one at $\bar p_c=0.662$. Since $|\Gamma|<1$ along the whole branch, the pressure decreases monotonically in all cases.}
\label{fig:gamma_DEFnegative}
\end{figure}

The two couplings differ in whether this regime can be reached. For the DEF coupling $\alpha_c=\beta\phi_c$ is unbounded. For $\beta=100$ and $\bar\lambda=5$ (Fig.~\ref{fig:gamma_DEFpositive}), $\Gamma$ grows from zero at the bifurcation, exceeds unity for $\bar p_c<0.552$, and the pressure maximum moves off center. A non-monotonic pressure was also found for neutron stars with the DEF coupling and $\beta>0$~\cite{Mendes:2016fby,Ji:2025ati}. For the MO coupling $\alpha_c^2<1/3$, so that $\Gamma<1/3$ for any $\beta$, and the pressure decreases monotonically along all the branches; an example for $\bar\lambda=5$ and $\beta=100$ is shown in Fig.~\ref{fig:gamma_MOpositive}. For $\beta<0$ both couplings give $|\Gamma|<1$ along all the branches computed here, and the pressure again decreases monotonically; an example for $\beta=-6$ and $\bar\lambda=10$ is shown in Fig.~\ref{fig:gamma_DEFnegative}, and the MO coupling gives the same behavior with much smaller $|\Gamma|$. In the pressure profiles of Figs.~\ref{fig:gamma_DEFpositive}--\ref{fig:gamma_DEFnegative}, the radial coordinate is the physical areal radius $A(\phi)\,r$, normalized to its value $R$ at the surface.


\section{Conclusions}
\label{sec:conclusions}

We have studied spontaneous scalarization of self-bound quark stars described by the equation of state of interacting quark matter~\cite{Zhang:2020jmb}, for the DEF and MO couplings and for both signs of $\beta$. 
The analysis is organized around the trace $T$ of the stress--energy tensor. The scalar field is sourced by $T$, and the GR configuration can become tachyonically unstable only where $\beta T>0$, so the sign of $T$ inside the star determines which sign of $\beta$ can scalarize it. In interacting quark matter the trace results from the competition between the bag constant, which makes it negative, and the interactions, which raise it, so that the interaction strength $\bar\lambda$ controls the trace profile directly. Previous studies of scalarized quark stars considered only weak or negative interactions, for which $T<0$ throughout the star, and were therefore restricted to $\beta<0$ ~\cite{Nazdik:2026uzw}.

In the bag model the trace is negative and uniform throughout the star, so that only $\beta<0$ can lead to scalarization. Interactions raise the trace and create an inner region with $T>0$, surrounded by an outer region with $T<0$ that extends up to the surface, since self-bound quark matter ends at a finite density. On the radially stable branch the inner region exists only for $\bar\lambda>\bar\lambda_c\simeq 1.017$, in stars with $C\gtrsim C^\star\simeq 0.291$. For neutron stars the corresponding compactness is smaller, $C\simeq 0.262$~\cite{Podkowka:2018gib,Ji:2025ati}: quark stars reach a vanishing central trace at a larger compactness than gravitationally bound neutron stars.

For $\beta<0$ the critical coupling reaches at most $\beta\simeq-4.35$, almost independently of $\bar\lambda$ and close to the value found for neutron stars~\cite{Harada:1997mr,Harada:1998ge}. 
Near this maximum the trace is negative throughout the star. Stronger interactions raise the trace and thus reduce its magnitude, which weakens the tachyonic region, but at fixed central pressure they also make the star more compact, which strengthens it, and the two effects nearly cancel. At high central pressure, by contrast, the inner region with $T>0$ opposes the instability, and the critical coupling becomes more negative as $\bar\lambda$ increases. As for neutron stars~\cite{Mendes:2016fby, Ji:2025ati}, the scalarized branches connect two points of the GR sequence, which are the same for both couplings.  Between these points the scalarized stars have larger radii than GR stars of the same mass on the stable branch. The deviations from GR are much smaller for the MO coupling, and the difference between the two couplings grows as $\beta$ becomes more negative: for $\beta=-6$ the DEF branches exceed the GR maximum mass for every $\bar{\lambda}$, whereas the MO branches exceed it only slightly, and only for small $\bar{\lambda}$.

For $\beta>0$, which requires the inner region with $T>0$, we have constructed scalarized quark stars for the first time.  On the radially stable branch the smallest coupling that triggers the instability is $\beta\simeq8.42$, reached in the stiff limit $\bar\lambda\to\infty$, smaller than the value $\beta_0\simeq15$ found for neutron stars described by a polytrope with adiabatic index $3$~\cite{Mendes:2016fby}, owing to the larger maximum compactness of the stiff quark-star sequence. The two couplings, which share the same onset, lead to qualitatively different branches. The DEF branches extend toward lower central pressures, where the GR star is linearly stable, and terminate before the central trace vanishes, whereas the MO branches extend toward higher central pressures. The two couplings also differ in the pressure profile, which is controlled by the ratio $\Gamma$ of the scalar force to the gravitational pull at the center. For the unbounded DEF coupling $\Gamma$ can exceed unity, and the pressure maximum then moves off center, whereas for the bounded MO coupling $\Gamma<1/3$ for any $\beta$, and the pressure decreases monotonically. The same behavior was found for neutron stars~\cite{Mendes:2016fby,Ji:2025ati}, although their trace vanishes at the surface rather than remaining negative. 

At high central pressure the GR sequences approach their limit through damped oscillations, with exponents fixed by the scale-free core of the star. We have shown that the critical couplings inherit these oscillations from the GR background, and that   the mass and   scalar charge of the MO branches with $\beta>0$ (the only branches considered here that extend to arbitrarily high central pressure) follow the same type of law. The stiff limit $\bar\lambda\to\infty$ differs in two respects. For $\beta>0$ the perturbation $\delta\phi$ itself oscillates in the scale-free core, and $\beta^{+}_{\rm crit}$ decreases monotonically to $1$ instead of oscillating. Along the MO branches the scalar field modifies the exponents, and its central value grows logarithmically with the central pressure.

The comparison of the two couplings separates the roles of the matter and of the coupling. The matter, through the trace, determines everything that does not depend on the nonlinear form of the coupling: the existence and size of the region with $T>0$, which sign of $\beta$ can scalarize the star, the thresholds $\beta^{\pm}_{\rm crit}$ and hence, for a given $\beta$, the bifurcation points, which are common to both couplings, and the high-pressure behavior of the GR sequence and of the thresholds. The nonlinear terms of the coupling determine the scalarized branches beyond the bifurcation points: how strongly the stars deviate from GR, the direction in which the branches extend for $\beta>0$, the magnitude of $\phi_c$ and of the scalar charge, whether the pressure maximum can move off center, and, for the MO coupling, the saturation that makes the branches nearly independent of $\beta$.

Observationally, for $\beta<0$ and a massless scalar, pulsar timing bounds the effective scalar coupling $\eta$ of a pulsar at its measured mass~\cite{Damour:1996ke,Zhao:2022vig}. The existing bounds were derived for neutron-star EOSs. For quark stars, the masses at which scalarization occurs depend on $\bar\lambda$ and $B_{\rm eff}$, so the same data would constrain these parameters together with $\beta$. For $\beta>0$, by contrast, the limiting factor is the compactness: the instability requires a GR star with $T>0$ in its core, and on the stable branch this occurs only for $C\gtrsim C^\star\simeq0.291$. This exceeds the compactness inferred for massive pulsars such as PSR~J0740+6620, $C\simeq0.22$--$0.25$~\cite{Fonseca:2021wxt,Miller:2021qha,Riley:2021pdl}. This regime therefore remains weakly constrained, and measurements of more compact stars would be needed to probe it.

Whether the scalarized configurations are realized depends on their stability and on an energy balance analysis: a scalarized star with a smaller total mass than the GR star of the same baryonic mass is energetically favored, and is then a plausible end state of the instability of the GR configuration~\cite{Mendes:2016fby}. The same analysis could also reveal the nature of the phase transition between the GR and the scalarized configurations. Spontaneous scalarization is usually described as a second-order transition~\cite{Damour:1993hw,Harada:1998ge}, but it has recently been found that this is not always the case~\cite{Unluturk:2025zie,Ozinan:2026bne}. We will address these questions in future work.

\begin{acknowledgments}
This work was supported in part by the Natural Sciences and Engineering Research Council of Canada. The research of S.K.\ is supported by FONDECYT Postdoctorado No.~3250501, a program of the Agencia Nacional de Investigaci\'on y Desarrollo (ANID), Chile.
\end{acknowledgments}

\appendix
\section{High-pressure limit}
\label{app:asymptotic}

As $\bar p_c$ increases past the maximum-mass point, the GR sequence $(\bar R,\bar M)$ winds into a spiral~\cite{Misner:1964zz,HTWW1965}, and the mass approaches a finite limit through damped oscillations, as for stars with a linear EOS~\cite{Chavanis:2007kn,Nilsson:2000zf}. Although these stars lie on the unstable branch, this limit explains the behavior of the GR sequences, of the critical couplings and of the MO branches at high $\bar p_c$.

\subsection{Scale-free limit}
\label{app:scalefree}

For $\bar p\gg1$ the EOS tends to a scale-free law $p=k\rho$. For finite $\bar\lambda$, expanding Eq.~\eqref{eq:IQM} gives
\begin{equation}
\bar p\simeq\frac{\bar\rho}{3}+\frac{4\sqrt3}{9\pi}\sqrt{\bar\lambda\,\bar\rho}-\frac13-\frac{4\bar\lambda}{9\pi^2}+\mathcal O\big(\bar\rho^{-1/2}\big),
\label{eq:IQMexp}
\end{equation}
so that $k=1/3$, as in the bag model. For $\bar\lambda\to\infty$ the EOS is $\bar p=\bar\rho-1/2$~\cite{Zhang:2020jmb}, and $k=1$. With no preferred length, Eqs.~\eqref{eq:STTOV} are then invariant under
\begin{equation}
(r,m,\rho,p,\phi)\mapsto(\ell r,\ell m,\ell^{-2}\rho,\ell^{-2}p,\phi),
\label{eq:scaling}
\end{equation}
since in geometric units mass scales as length and density as length$^{-2}$. Following Ref.~\cite{Chavanis:2007kn}, we introduce the variables $y=2m/r$, $Q=4\pi r^2A^4\rho$ and $z=r\psi$, which are invariant under Eq.~\eqref{eq:scaling}, and $t=\ln r$, for which the scaling is a shift. Eqs.~\eqref{eq:STTOV} become
\begin{equation}
\begin{aligned}
\frac{dy}{dt}&=2Q+(1-y)z^2-y,\\
\frac{dz}{dt}&=z+\frac{\alpha(1-3k)Q+(1-k)Qz-(2-y)z}{1-y},\\
\frac{dQ}{dt}&=Q\left(2+4\alpha z-\frac{1+k}{k}\left(\frac{kQ+y/2}{1-y}+\frac{z^2}{2}+\alpha z\right)\right),
\end{aligned}
\label{eq:autonomousST}
\end{equation}
which is autonomous when $\alpha$ is constant: on the GR branch, $z=\alpha=0$, and for the MO coupling when $\sqrt3|\beta\phi|\gg1$, where $|\alpha_{\rm MO}|\simeq1/\sqrt3$.

Scalar perturbations of the GR branch follow from the same system. With $\alpha=\beta\,\delta\phi$ and $z=d\delta\phi/dt$, the scalar enters the equations for $y$ and $Q$ only at second order, and the equation for $z$ gives
\begin{equation}
\frac{d^2\delta\phi}{dt^2}+\frac{1-(1-k)Q}{1-y}\,\frac{d\delta\phi}{dt}+\frac{(3k-1)Q}{1-y}\,\beta\,\delta\phi=0 ,
\label{eq:deltaphi}
\end{equation}
where $\beta$ multiplies the trace, $T=(3k-1)\rho$.

When the system is autonomous, a regular star approaches a fixed point of the flow. A small displacement from it evolves as $e^{{\rm Re}\,\sigma\,t}\cos({\rm Im}\,\sigma\,t+\varphi)$, where $\sigma_\pm={\rm Re}\,\sigma\pm i\,{\rm Im}\,\sigma$ are the complex eigenvalues of the linearized system, with ${\rm Re}\,\sigma<0$. At the fixed point $Q$ is constant, so that $A^4\rho\propto r^{-2}$. On the GR branch, where $A=1$, this gives $\rho\propto r^{-2}$; on the MO branches $A$ can also vary with $r$, and we write in general $\rho\propto r^{-s}$. The core radius then scales as $\bar p_c^{-1/s}$, while the radius at which $\bar p\sim1$ does not depend on $\bar p_c$, so the scale-free core extends over $\Delta t=s^{-1}\ln\bar p_c+{\rm const}$. Global quantities therefore obey the oscillation law
\begin{equation}
\bar M(\bar p_c)=\bar M_\infty+\mathcal A\,\bar p_c^{-\gamma}\cos\left(\omega\ln\bar p_c+\varphi\right),\qquad
\gamma=\frac{|{\rm Re}\,\sigma|}{s},\quad \omega=\frac{|{\rm Im}\,\sigma|}{s}.
\label{eq:damped}
\end{equation}
The exponents are fixed by the fixed point, whereas the limit, the amplitude and the phase depend on $\bar\lambda$ and are obtained by fitting the numerical sequences.

\subsection{GR sequences and critical couplings}
\label{app:asymptoticGR}

\begin{figure}[H]
\centering
\includegraphics[width=0.3\linewidth]{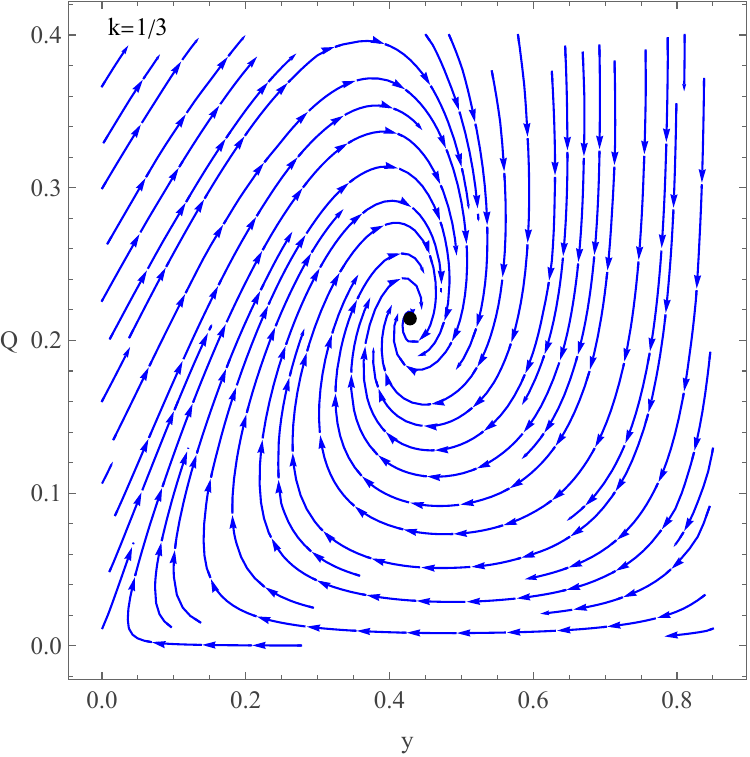}\hspace{0.05\linewidth}
\includegraphics[width=0.3\linewidth]{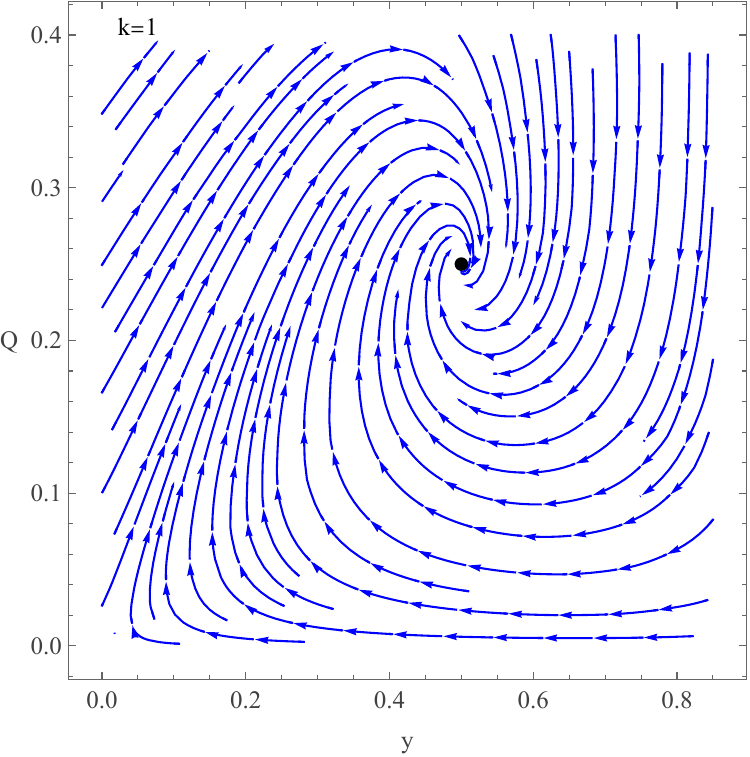}
\caption{Flow of the autonomous system~\eqref{eq:autonomousST} on the GR branch in the plane $(y,Q)=(2m/r,4\pi r^2\rho)$ for $k=1/3$ (left) and $k=1$ (right). The trajectories wind into the fixed points $\mathcal P_1$ (left) and $\mathcal P_2$ (right), marked by black dots.}
\label{fig:phase}
\end{figure}

On the GR branch, where $z=0$ and $s=2$, the fixed point $(y_\star,Q_\star)$, its eigenvalues and the resulting exponents of Eq.~\eqref{eq:damped} are, for $k=1/3$,
\begin{equation}
\mathcal P_1=\left(\frac37,\frac{3}{14}\right),\qquad \sigma_\pm=-\frac34\pm\frac{\sqrt{47}}{4}\,i,\qquad
\gamma=\frac38,\quad \omega=\frac{\sqrt{47}}{8}\simeq0.857,
\label{eq:P1}
\end{equation}
and for $k=1$,
\begin{equation}
\mathcal P_2=\left(\frac12,\frac14\right),\qquad \sigma_\pm=-1\pm\sqrt3\,i,\qquad
\gamma=\frac12,\quad \omega=\frac{\sqrt3}{2}\simeq0.866
\label{eq:P2}
\end{equation}
(Fig.~\ref{fig:phase}). The mass therefore follows the law~\eqref{eq:P1} for finite $\bar\lambda$ and the law~\eqref{eq:P2} for $\bar\lambda\to\infty$.

The critical coupling $\beta_{\rm crit}$ is not a variable of the autonomous system but an eigenvalue of the perturbation equation~\eqref{eq:marginal} on the GR background, which reduces to Eq.~\eqref{eq:deltaphi} in the scale-free core. A small displacement of the background from the fixed point shifts the eigenvalue by a proportional amount. Therefore, as long as $\delta\phi$ does not itself oscillate in the core, $\beta_{\rm crit}$ inherits the damped oscillations of the background and follows Eq.~\eqref{eq:damped}, with $\bar M$ replaced by $\beta_{\rm crit}$ and with the same exponents.

For $k=1/3$ the trace vanishes, $\beta$ drops out of Eq.~\eqref{eq:deltaphi}, and the regular solution is $\delta\phi={\rm const}$. Both $\beta^{\pm}_{\rm crit}$ then follow Eq.~\eqref{eq:damped} with the exponents~\eqref{eq:P1}.

For $k=1$, Eq.~\eqref{eq:deltaphi} at $\mathcal P_2$ becomes
\begin{equation}
\frac{d^2\delta\phi}{dt^2}+2\,\frac{d\delta\phi}{dt}+\beta\,\delta\phi=0,\qquad
\delta\phi\propto e^{\left(-1\pm\sqrt{1-\beta}\right)t}.
\label{eq:deltaphistiff}
\end{equation}
For $\beta<0$ the exponents are real and the regular solution grows monotonically through the core, so that $\beta^-_{\rm crit}$ follows Eq.~\eqref{eq:damped} with the exponents~\eqref{eq:P2}. For $\beta>1$, instead, $\delta\phi$ oscillates in the core with frequency $\sqrt{\beta-1}$. Regularity at the center and the matching to the exterior require the nodeless mode to accumulate a phase $\pi$ along the core, up to a constant shift of its length, $\sqrt{\beta-1}\,(\Delta t+{\rm const})\simeq\pi$. Since $\Delta t=\frac12\ln\bar p_c+{\rm const}$,
\begin{equation}
\beta^{+}_{\rm crit}\simeq1+\frac{\pi^2}{\left(\frac12\ln\bar p_c+c\right)^2},
\label{eq:betaplus}
\end{equation}
with $c$ a constant. Hence $\beta^{+}_{\rm crit}$ does not oscillate but decreases monotonically to $1$, and only logarithmically slowly.

\begin{figure}[H]
\centering
\includegraphics[width=0.32\textwidth]{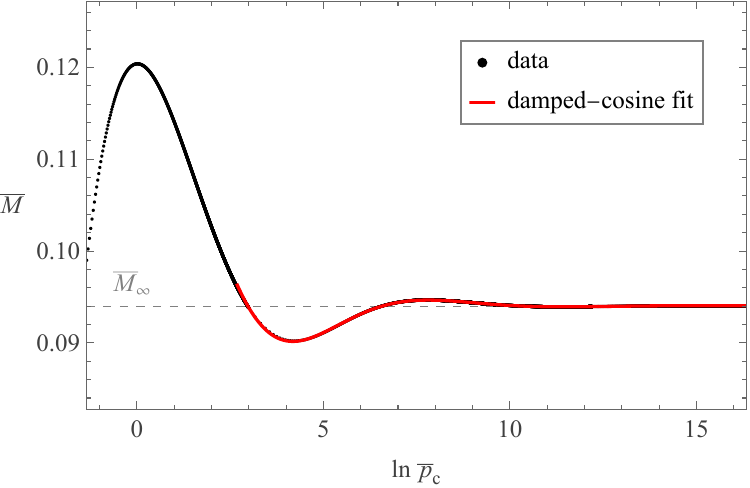}\hfill
\includegraphics[width=0.32\textwidth]{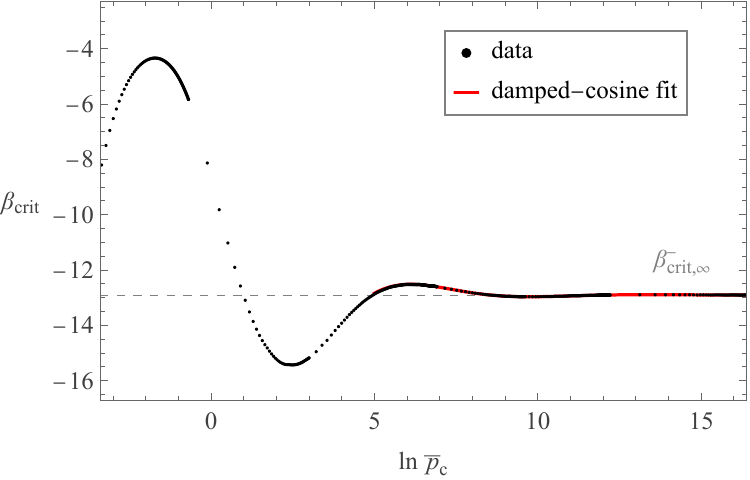}\hfill
\includegraphics[width=0.32\textwidth]{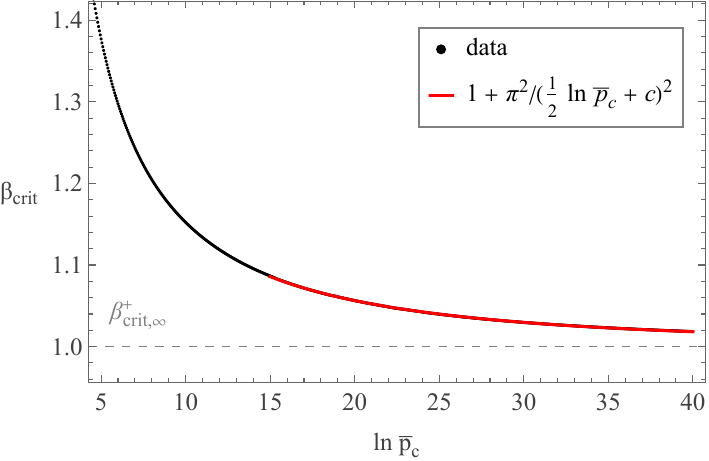}
\caption{Approach to the high-pressure limit for $\bar\lambda\to\infty$: $\bar M$ (left), $\beta^{-}_{\rm crit}$ (middle) and $\beta^{+}_{\rm crit}$ (right). Black points are the numerical sequence, red curves are fits of Eq.~\eqref{eq:damped} (left, middle) and Eq.~\eqref{eq:betaplus} (right), and dashed lines mark the limits of Table~\ref{tab:asymptotic}.}
\label{fig:fits}
\end{figure}

The numerical sequences confirm these laws. Table~\ref{tab:asymptotic} gives the limits and the fitted exponents for $\bar\lambda=0$, $10$ and $\bar\lambda\to\infty$, and Fig.~\ref{fig:fits} shows the last case.

\begin{table}[H]
\caption{High-pressure limits of the mass and of the critical couplings. The limits are obtained from fits of Eq.~\eqref{eq:damped} with $\gamma$ and $\omega$ fixed to their analytic values, Eqs.~\eqref{eq:P1} and~\eqref{eq:P2}, and the fitted $\gamma$ and $\omega$ with both left free. For $\bar\lambda\to\infty$, $\beta^{+}_{\rm crit}$ follows Eq.~\eqref{eq:betaplus} and its limit is analytic.}
\label{tab:asymptotic}
\begin{ruledtabular}
\begin{tabular}{l cc ccc ccc cc}
 & \multicolumn{8}{c}{Numerical} & \multicolumn{2}{c}{Analytic}\\
\cline{2-9}\cline{10-11}
 & \multicolumn{2}{c}{$\bar\lambda=0$} & \multicolumn{3}{c}{$\bar\lambda=10$} & \multicolumn{3}{c}{$\bar\lambda\to\infty$} & & \\
\cline{2-3}\cline{4-6}\cline{7-9}
 & $\bar M_\infty$ & $\beta^{-}_{{\rm crit},\infty}$ & $\bar M_\infty$ & $\beta^{-}_{{\rm crit},\infty}$ & $\beta^{+}_{{\rm crit},\infty}$ & $\bar M_\infty$ & $\beta^{-}_{{\rm crit},\infty}$ & $\beta^{+}_{{\rm crit},\infty}$ & $k=1/3$ & $k=1$\\
\hline
Limit & $0.03762$ & $-6.753$ & $0.08381$ & $-9.794$ & $6.185$ & $0.09403$ & $-12.901$ & $1$ & --- & ---\\
\hline
$\gamma$ & $0.377$ & $0.367$ & $0.379$ & $0.378$ & $0.382$ & $0.500$ & $0.504$ & --- & $3/8$ & $1/2$\\
$\omega$ & $0.864$ & $0.853$ & $0.859$ & $0.869$ & $0.867$ & $0.872$ & $0.874$ & --- & $0.857$ & $0.866$\\
\end{tabular}
\end{ruledtabular}
\end{table}

\subsection{Scalarized branches of the MO coupling}
\label{app:asymptoticST}

Along the MO branches with $\beta>0$ (Sec.~\ref{sec:scal_pos_MO}) the coupling saturates in the core, and Eqs.~\eqref{eq:autonomousST} hold with $\alpha=1/\sqrt3$.

For finite $\bar\lambda$ the fixed point is again $\mathcal P_1$, with $z_\star=0$, so $\bar M$ and $-\eta$ follow the law~\eqref{eq:P1}, with limits different from those of the GR sequence. The central field is not a global quantity: it accumulates the gradient $z$ along the whole core, down to the core radius $\propto\bar p_c^{-1/2}$. There the leading correction to $p=\rho/3$ in Eq.~\eqref{eq:IQMexp}, of relative order $\sqrt{\bar\lambda/\bar p}$, sources $z$ and adds a non-oscillating term,
\begin{equation}
\phi_c\simeq\phi_{c,\infty}+a\,\bar p_c^{-1/2}+\mathcal{A}\,\bar p_c^{-\gamma}\cos(\omega\ln\bar p_c+\vartheta).
\label{eq:phicfinite}
\end{equation}

\begin{figure}[H]
\centering
\includegraphics[width=0.32\textwidth]{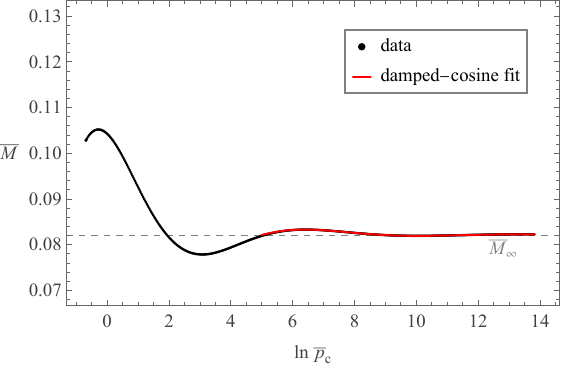}\hfill
\includegraphics[width=0.32\textwidth]{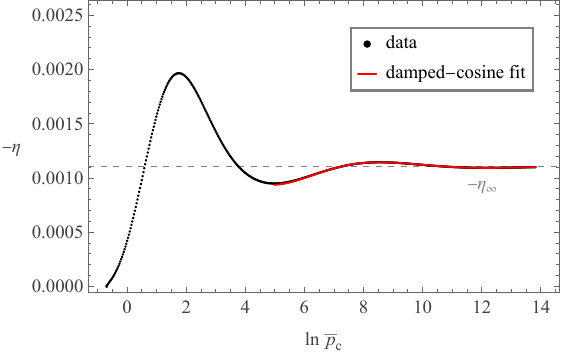}\hfill
\includegraphics[width=0.32\textwidth]{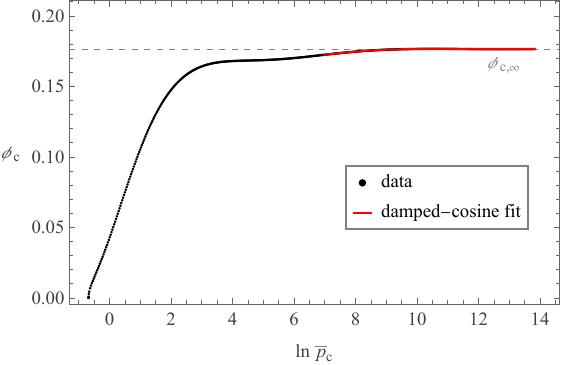}
\caption{Approach to the high-pressure limit along the scalarized MO branch for $\bar\lambda=10$ and $\beta=100$: $\bar M$ (left), $-\eta$ (middle) and $\phi_c$ (right) as functions of $\ln\bar p_c$. Black points are the numerical branch, red curves are fits of Eq.~\eqref{eq:damped} (left, middle) and Eq.~\eqref{eq:phicfinite} (right), and horizontal dashed lines mark the fitted limits (Table~\ref{tab:asymptoticST}).}
\label{fig:fitsscalarizedlambdafinite}
\end{figure}

\begin{figure}[H]
\centering
\includegraphics[width=0.32\textwidth]{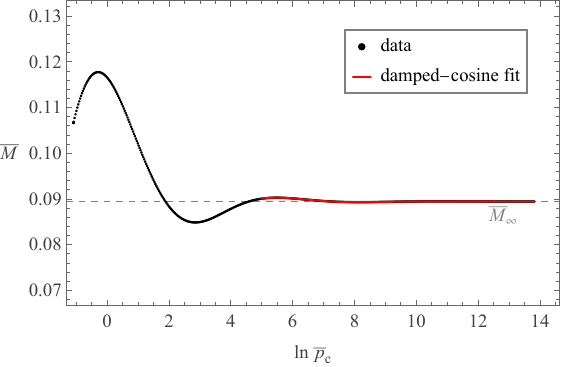}\hfill
\includegraphics[width=0.32\textwidth]{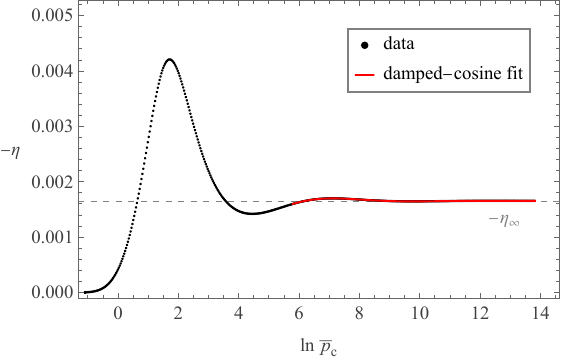}\hfill
\includegraphics[width=0.32\textwidth]{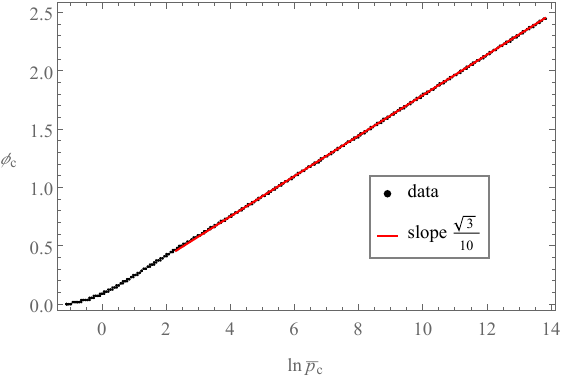}
\caption{Same as Fig.~\ref{fig:fitsscalarizedlambdafinite} for $\bar\lambda\to\infty$ and $\beta=200$. Red curves in the left and middle panels are fits of Eq.~\eqref{eq:damped} with the exponents~\eqref{eq:P3}; in the right panel the red line has the slope $\sqrt3/10$ of Eq.~\eqref{eq:phicslope}, with only its offset fitted.}
\label{fig:fitsscalarized}
\end{figure}

For $\bar\lambda\to\infty$ the fixed point $(y_\star,Q_\star,z_\star)$ has a nonzero scalar gradient. There $A^4\propto r^{-4/7}$, so that $\rho\propto r^{-10/7}$, i.e.\ $s=10/7$, and
\begin{equation}
\mathcal P_3=\left(\frac{6}{13},\frac{3}{14},-\frac{\sqrt3}{7}\right),\qquad
\sigma_\pm=-\frac{13}{14}\pm\frac{\sqrt{559}}{14}\,i,\qquad
\gamma=\frac{13}{20},\quad \omega=\frac{\sqrt{559}}{20}\simeq1.182 ,
\label{eq:P3}
\end{equation}
with a third, real eigenvalue $-13/7$. $\bar M$ and $-\eta$ follow Eq.~\eqref{eq:damped} with these exponents. Since $z_\star\neq0$, the central field grows logarithmically with the central pressure,
\begin{equation}
\frac{d\phi_c}{d\ln\bar p_c}=\frac{|z_\star|}{s}=\frac{\sqrt3}{10}\simeq0.173 .
\label{eq:phicslope}
\end{equation}
The numerical branches confirm these laws, as shown for two examples in Table~\ref{tab:asymptoticST} and Figs.~\ref{fig:fitsscalarizedlambdafinite} and~\ref{fig:fitsscalarized}.

\begin{table}[H]
\caption{Asymptotic behavior along the scalarized MO branches for $\bar\lambda=10$, $\beta=100$ and $\bar\lambda\to\infty$, $\beta=200$. Limits and exponents from fits of Eq.~\eqref{eq:damped} ($\bar M$, $-\eta$) and Eq.~\eqref{eq:phicfinite} ($\phi_c$) with $\gamma$ and $\omega$ left free; for $\bar\lambda\to\infty$, $\phi_c$ grows with the slope~\eqref{eq:phicslope}. The analytic exponents are given by Eq.~\eqref{eq:P1} for $k=1/3$ and Eq.~\eqref{eq:P3} for $k=1$.}
\label{tab:asymptoticST}
\begin{ruledtabular}
\begin{tabular}{l ccc ccc cc}
 & \multicolumn{6}{c}{Fit} & \multicolumn{2}{c}{Analytic}\\
\cline{2-7}\cline{8-9}
 & \multicolumn{3}{c}{$\bar\lambda=10$, $\beta=100$} & \multicolumn{3}{c}{$\bar\lambda\to\infty$, $\beta=200$} & & \\
\cline{2-4}\cline{5-7}
 & $\bar M$ & $-\eta$ & $\phi_c$ & $\bar M$ & $-\eta$ & $\phi_c$ & $k=1/3$ & $k=1$\\
\hline
Limit & $0.08221$ & $1.10\times10^{-3}$ & $0.1767$ & $0.08944$ & $1.65\times10^{-3}$ & --- & --- & ---\\
\hline
$\gamma$ & $0.380$ & $0.385$ & $0.380$ & $0.650$ & $0.623$ & --- & $3/8$ & $13/20$\\
$\omega$ & $0.858$ & $0.863$ & $0.857$ & $1.180$ & $1.190$ & --- & $0.857$ & $1.182$\\
\end{tabular}
\end{ruledtabular}
\end{table}

\bibliography{Refs}

\end{document}